%% file: latest_QRBM.tex
\documentclass[aps,prx,letterpaper,reprint,twocolumn,floatfix,superscriptaddress,notitlepage,usenames,dvipsnames,svgnames,x11names,table,nofootinbib,longbibliography]{revtex4-2}

\pdfoutput=1

\usepackage[utf8]{inputenc}
\usepackage[T1]{fontenc}
\usepackage[english]{babel}
\usepackage{amssymb,amsfonts,mathtools}
\usepackage{caption}
\usepackage{amsthm, amsmath}
\usepackage{bm}
\usepackage{booktabs}
\usepackage{microtype}
\usepackage{graphicx}
\usepackage{enumitem}
\usepackage{braket}
\usepackage{xcolor}
\usepackage{subcaption}
\usepackage{tikz}
\usepackage{caption}
\usepackage{ragged2e}

\usetikzlibrary{positioning}

\newtheorem{definition}{Definition}

\definecolor{quantumviolet}{HTML}{53257F}
\definecolor{quantumgray}{HTML}{555555}

\usepackage[pdfusetitle]{hyperref}
\hypersetup{pdflang={English},colorlinks=true,linkcolor=RoyalBlue,citecolor=RoyalBlue,urlcolor=ForestGreen,breaklinks=true}
\usepackage{orcidlink}


\newcommand{\Tr}{\operatorname{Tr}}

\newcommand{\TVD}{D_{\mathrm{TV}}}
\newcommand{\DKL}{D_{\mathrm{KL}}}
\newcommand{\sqRBM}{\mathrm{sqRBM}}
\newcommand{\RBM}{\mathrm{RBM}}

\newcommand{\Wh}{\mathcal W_h}
\newcommand{\Nloc}{\mathcal N^{(k)}}

\newtheorem{proposition}{Proposition}

\begin{document}
\raggedbottom 

\title{Local Connectivity in Quantum Generative Models: When Less Is Enough
}

\author{Harkirat Verma\,\orcidlink{0009-0005-1922-8931}}
\email{hv24rs097@iiserkol.ac.in}
\author{Sourin Das}
\email{sourin@iiserkol.ac.in}

\affiliation{DPS, Indian Institute of Science Education and Research Kolkata, Mohanpur, Nadia 741246, India}

\begin{abstract}
In classical restricted Boltzmann machines (RBMs) with $n$ visible and $m$ hidden units, coupling each hidden unit to $k$ visible units merely cuts per-step evaluation cost from $O(nm)$ to $O(km)$ operations, so all-to-all connectivity is the default. Reducing $k$ in quantum Boltzmann machines (QBMs) also cuts operations; however, extra couplings here require noisy physical gates rather than the reliable arithmetic operations of classical RBMs, adding overhead and error. Finding the fewest couplings therefore pays off more in QBMs, which we formalise as the minimum sufficient connectivity $k^*(q,\epsilon)$: the smallest $k$ at which a given model learns a target distribution $q$ within tolerance $\epsilon$. Using semi-quantum RBMs (sqRBMs) as a testbed, we find $k^*<n$ on standard benchmarks for every target except parity, which provably requires full connectivity. To probe target dependence, we introduce a physically grounded continuously tunable family of targets for generative models built from monitored quantum circuits that exhibit measurement-induced phase transitions. A single parameter, the measurement rate $p$, controls entanglement and continuously tunes the learning difficulty of the output bitstring distributions. As the rate increases, $k^*$ falls steadily from near $n$ to $1$ for all visible system sizes studied ($n\le 12$). At matched numbers of visible and hidden units, sqRBMs require no more connectivity on average than classical RBMs and reach target accuracy on the hardest targets, where classical models mostly fail. For Gibbs-state preparation circuits compiled to an IBM heavy-hex device, lowering $k$ sharply cuts the routing-dominated two-qubit gate count. Connectivity in QBMs is thus not a fixed default but a target-dependent design choice. We release the generator and training code so others can test their own models on this benchmark.

\end{abstract}

\maketitle

\section{Introduction}\label{sec:introduction}

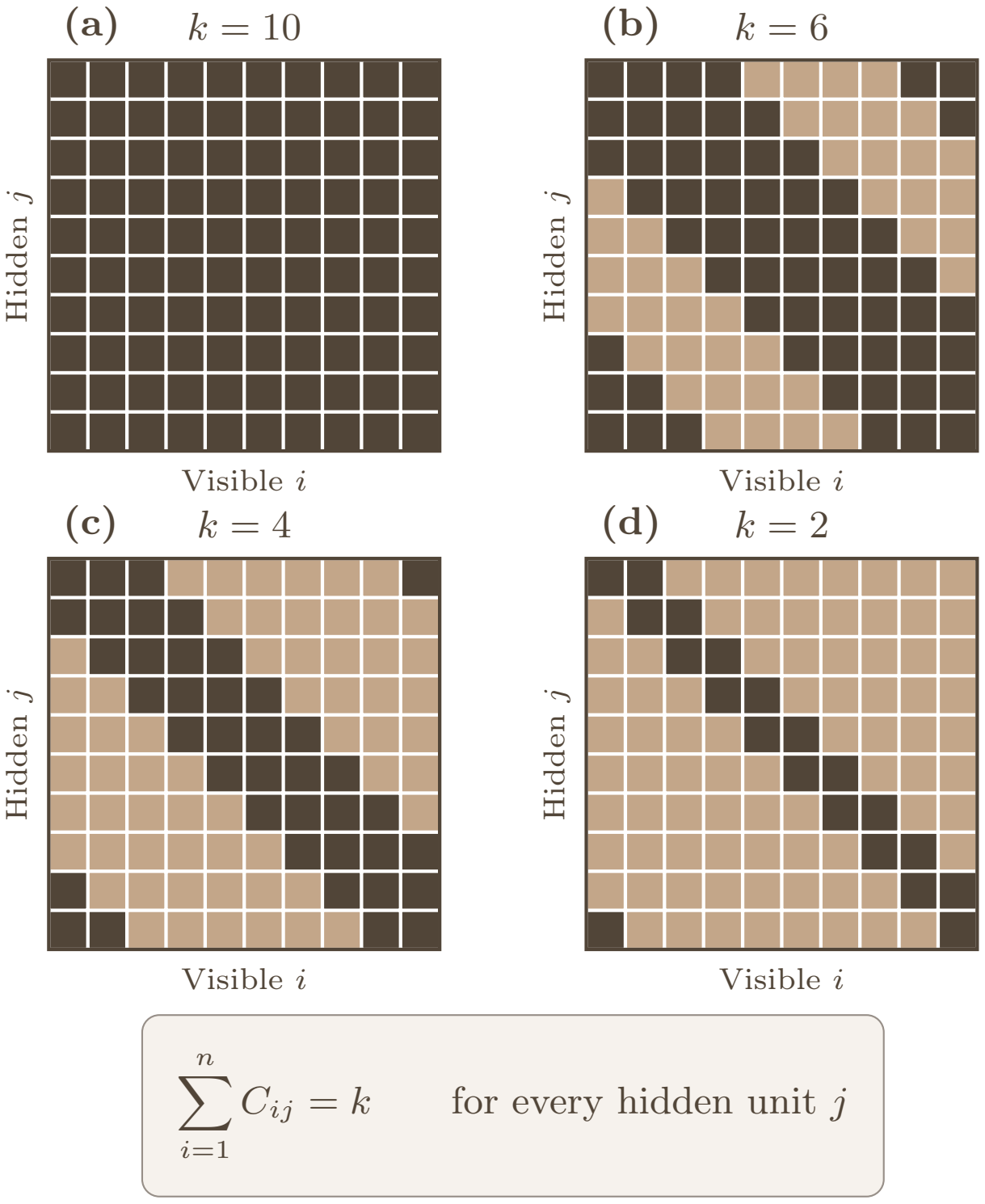
\begin{figure}[htbp]
    \centering
    \input{connectivity_figure}
    \caption{\textbf{Visualisation of Geometrically Local Connectivity: }Transformation of a general qRBM into a $k$-local architecture in terms of what the connectivity matrix $C$ looks like, with each element $C_{ij}$ deciding whether the $i$-th visible qubit is connected to the $j$-th hidden qubit. In the above graphic, the dark squares correspond to the non-trivial weights between visible and hidden qubits, while the light squares correspond to $w_{ij} = 0$. From (a) to (d) the value of `k' is decreased so as to show the effect of decreasing connectivity. }
    \label{fig:qrbm-to-local}
\end{figure}

Boltzmann machines (BMs) are among the earliest energy-based generative models which provide a probabilistic framework in which a data distribution is represented through the Gibbs distribution of an effective energy function \cite{Ackley1985,Hinton_2002}. Their restricted architecture, the restricted Boltzmann machine (RBM), made learning substantially more tractable while retaining considerable representational power \cite{Hinton_2002,HintonOsinderoTeh2006, Salakhutdinov2010}. RBMs and their deep extensions subsequently became an important class of generative models and have been widely used for unsupervised learning and representation learning \cite{Hinton2006,SalakhutdinovHinton2009}. Beyond conventional machine learning, RBMs have also emerged as flexible variational representations of quantum many-body states, where neural-network parameters encode amplitudes and correlations that can be optimised directly from quantum-mechanical data or expectation values \cite{CarleoTroyer2017,TorlaiMelko2016,TorlaiMelko2020}. These developments established a fruitful connection between generative modelling, statistical mechanics, and quantum many-body physics.

Quantum Boltzmann machines (QBMs) extend this framework by replacing the classical energy function with a parameterised quantum Hamiltonian and the classical Boltzmann distribution with a quantum Gibbs state \cite{qbm_amin,KieferovaWiebe2017,Biamonte2017}.  This extension is attractive because a quantum Hamiltonian with its noncommutativity allows the model to incorporate genuinely quantum correlations and enlarges the class of states and distributions accessible to the generative model \cite{qbm_amin,KieferovaWiebe2017, Li2020}. QBMs, therefore, form one of several approaches to quantum generative learning, alongside quantum circuit Born machines, quantum generative adversarial networks, and other variational quantum models \cite{Biamonte2017, Rudolph2024}. Their statistical-mechanical formulation, however, comes with a significant computational cost. The very characteristic that makes QBMs attractive, their non-commutativity makes the evaluation of Gibbs-state observables and their derivatives nontrivial \cite{qbm_amin,KieferovaWiebe2017}. Training generic noncommuting QBMs can consequently require thermal-state preparation, quantum measurements, or approximations whose cost grows rapidly with system size and Hamiltonian complexity.

These considerations motivate structured QBM architectures in which quantum structure is retained while part of the model remains analytically or computationally tractable. The semi-quantum restricted Boltzmann machine (sqRBM) introduced by Demidik \textit{et al.} provides one such construction \cite{sqrbm_Demidik}. In an sqRBM, the commuting visible sector permits analytical expressions for output probabilities and gradients, making the model a useful setting in which to study the relationship between quantum expressivity and architectural constraints.


Sparse and local connectivity has been previously investigated in classical RBMs and neural-network quantum states as a means of reducing model complexity and exploiting the structure of physical systems~\cite{Pilati2020,Lee2011,TorlaiMelko2020}. Previous work has also
related network connectivity to the range of correlations and the entanglement of the represented states~\cite{DengLiDasSarma2017,ChenDeng2018,Lu2020}. In particular, Ref.~\cite{sarma_frbm} introduced a \textit{further} restricted Boltzmann machine (FRBM), in which each hidden unit couples only to a few neighbouring visible units, and showed that it represents topological states such as the toric-code ground state exactly, with a number of parameters that grows only linearly with system size. These works use connectivity to represent specific, known quantum states. Here we ask a complementary question: how much connectivity a generative model needs to learn a given target distribution to a prescribed accuracy, and how this requirement changes with the target. For quantum Boltzmann machines the question also has a practical side, since every visible--hidden coupling must be realised as a two-qubit interaction on hardware with limited connectivity. 

This distinction motivates the perspective adopted here, as described in Fig. \ref{fig:qrbm-to-local}. Rather than treating connectivity solely as a hardware constraint or imposing sparsity a priori, we regard interaction connectivity as a resource of a generative model. For an sqRBM with $n$ visible units and $m$ hidden units, restricting each hidden unit to couple to $k$ visible units reduces the number of interaction parameters from $O(nm)$ to $O(km)$, providing the user with a finer control on the parameter count. The parameter reduction is immediate, but the more interesting question is whether the resulting loss of connectivity necessarily entails a corresponding loss in generative accuracy. In particular, the relevant quantity should depend not only on the architecture but also on the structure of the distribution that the model is required to learn \cite{data_inspired_QCBM}. We therefore introduce the minimum sufficient connectivity, $k^*(q,\epsilon)$, defined as the minimum interaction connectivity required to represent a target distribution $q$ to within an error tolerance of $\epsilon$. In contrast to a fixed architectural notion of sparsity, $k^*(q,\epsilon)$ asks how much connectivity is actually needed for a specified learning task. We quantify the resulting approximation using the KL Divergence ($\DKL$), while we use the Total Variation Distance ($\TVD$) to compare across various system sizes, and examine how the required connectivity scales relative to the available number of hidden units and interaction parameters.

A systematic investigation of this relationship, however, requires target distributions whose structural complexity can be varied continuously while keeping the generative architecture fixed. Measurement-induced phase transitions (MIPTs) provide a useful inspiration for constructing such target distributions of tunable complexity. In hybrid quantum dynamics, the competition between unitary evolution and measurements produces distinct regimes of entanglement and correlations \cite{LiChenFisher2018,SkinnerRuhmanNahum2019,ChoiEtAl2020}. Motivated by this behaviour, we construct a Continuously Tunable Target Family (CTTF) to systematically investigate how the connectivity required for generative learning changes with target complexity.

Our results are as follows. On the benchmark distributions of Ref.~\cite{sqrbm_Demidik}, $k^*$ lies below $n$ for every target except parity, for which we prove that no $k<n$ reaches a divergence below $\ln 2$, so that its failure is representational rather than an optimisation artifact. Along the CTTF, whose measurement rate tunes the entanglement of the states and thereby bounds the correlations that the targets can carry across any cut, there is a monotonic decrease in required connectivity, where $k^*$ decreases steadily from $k\approx n$ to one, so that $k<n$ suffices for most targets. On this family, the semi-quantum model never requires more connectivity than a classical RBM with the same hardware footprint. Reducing $k$ also lowers the cost of preparing the model's thermal state on hardware: on an IBM heavy-hex device, going from $k=n$ to $k=1$ reduces the two qubit gate count ninefold at $n=11$ and $m=30$. 

The paper is organised as follows. Section~\ref{sec:qbm} reviews quantum Boltzmann machines and the sqRBM. Section~\ref{sec:connectivity} defines the $k$-local architecture, and Sec.~\ref{sec:benchmarks} introduces the target distributions, including the CTTF. Section~\ref{sec:results} presents the results: the calibration of the hidden layer, the dependence of the error on connectivity for the benchmarks and for the CTTF, the parameter and hardware cost, and the comparison with the classical RBM. Section~\ref{sec:discussion} discusses their interpretation and limitations.

\section{Background}\label{sec:qbm}

Consider visible and hidden Hilbert spaces $\mathcal H_v$ and $\mathcal H_h$, with total Hilbert space $ \mathcal H=\mathcal H_v\otimes\mathcal H_h $ . A generic parameterised QBM Hamiltonian can be written as \cite{qbm_2, KieferovaWiebe2017}
\begin{equation*}
    H(\boldsymbol\theta)=\sum_{\alpha}\theta_\alpha H_\alpha,
\end{equation*}
where the $H_\alpha$ are Hermitian operators, typically Pauli strings. The corresponding Gibbs state is
\begin{equation}
    \rho_{\boldsymbol\theta}
    =\frac{e^{-\beta H(\boldsymbol\theta)}}{Z(\boldsymbol\theta)},
    \qquad
    Z(\boldsymbol\theta)=\Tr\!\left[e^{-\beta H(\boldsymbol\theta)}\right].
    \label{eq:gibbs}
\end{equation}
For a computational-basis visible configuration $v$, one can define a projector in the visible subsystems, $\Pi_v=\ket{v}\bra{v}\otimes I_h$.
The model probability of observing $v$ is thus defined as 
\begin{equation}
    p_{\boldsymbol\theta}(v)=\Tr\!\left[\Pi_v\rho_{\boldsymbol\theta}\right]
    \label{eq:visible-probability}
\end{equation}


Training aims at minimising any discrepancy between the target distribution's $q(v)$ and $p_{\boldsymbol\theta}(v)$. In this paper, we use two metrics: the Kullback--Leibler Divergence (KLD)  
\begin{equation} \DKL(q\|p_\theta)= \sum_v q(v)\log( q(v) / p_\theta(v) ) \label{eq:KLD}\end{equation}
and the Total Variation Distance (TVD) 
\begin{equation} \TVD(q,p_\theta)=\frac{1}{2}\sum_v|q(v)-p_\theta(v)| \label{eq:tvd}\end{equation} 
Note that $\TVD$ is used as it is bounded between 0 and 1, and has an operational interpretation regarding the largest difference any single event can have. Further, there is the Pinsker inequality, which one can use to compare the two quantities \cite{reid2009_pinsker}
\begin{equation}
    \TVD \leq \sqrt{\frac{\DKL}{2}}
    \label{eq:pinskers}
\end{equation}
For system-size comparisons, the $\TVD$ will be used, while $\DKL$ is used for optimisation and analysis. 

\begin{figure}
    \centering
    \includegraphics[width=0.6\linewidth]{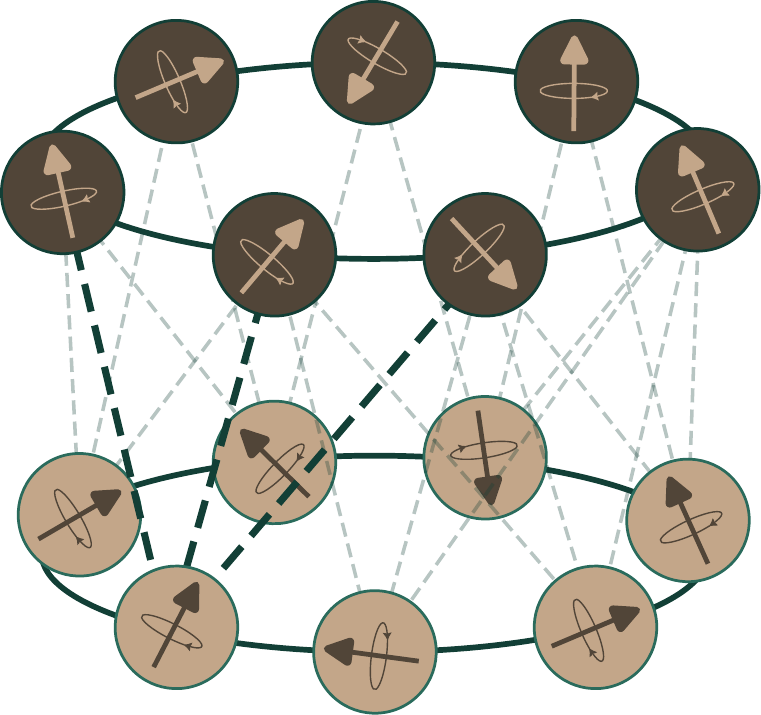}
    \caption{\textbf{$k$-local quantum restricted Boltzmann machine (qRBM).} A qRBM consists of a visible and a hidden layer (dark and light circles, respectively), with couplings only between layers. These inter-layer couplings are usually all-to-all, regardless of the structure of the target distribution. In a $k$-local architecture, each hidden unit instead couples only to the $k$ nearest visible units, with $k$ treated as a hyperparameter. The two layers are drawn as separate rings, reflecting the periodic one-dimensional arrangement used to define these neighbourhoods. The dotted lines show the $k=3$ neighbourhood of one hidden unit.}
    \label{fig:connectivity_fig_periodic}
\end{figure}

For generic noncommuting Hamiltonians, differentiating Eq.~\eqref{eq:visible-probability} with respect to a parameter produces operator-ordering corrections. This is one of the central obstacles in generic QBM training \cite{qbm_amin,qbm_BP, sqrbm_Demidik}.

\subsection{Semi-Quantum Restricted Boltzmann Machines}\label{sec:sqrbm}

The sqRBM restricts the visible sector to a commuting $Z$ basis while allowing a set of noncommuting Pauli operators on the hidden qubits \cite{sqrbm_Demidik}. With $n$ visible qubits and $m$ hidden qubits, its Hamiltonian is
\begin{equation*}
H=H_v+H_h+H_{\mathrm{int}},
\end{equation*}
where
\begin{align}
H_v =\sum_{i=1}^{n}a_i^Z&\sigma_i^Z, \qquad H_h =\sum_{j=1}^{m}\sum_{P\in\Wh}b_j^P\sigma_j^P, \notag \\
H_{\mathrm{int}}&=\sum_{i=1}^{n}\sum_{j=1}^{m}\sum_{P\in\Wh}
 w_{ij}^{Z,P}\sigma_i^Z\sigma_j^P
\label{eq:sqrbm-H}
\end{align}
Here $\Wh\subseteq\{X,Y,Z\}$ specifies the allowed hidden Pauli operators. For $\Wh=\{Z\}$ the model reduces to the classical RBM. For $\Wh=\{X,Y,Z\}$, called the XYZ sqRBM, the hidden sector is maximally noncommuting.
The restrictions in the visible-sector structure gives the following commutation relations
\begin{equation}
    [H,\Pi_v]=0,
    \qquad
    [H,\sigma_i^Z]=0.
    \label{eq:commutation}
\end{equation}
Thus the Hamiltonian decomposes into invariant visible sectors, as proved in the appendix Section \ref{app:sector}. Importantly, with some algebraic manipulation, one can explicitly derive the closed form of the sqRBM probability, 
\begin{equation}
\widetilde p(v)=\exp \left(-\beta \sum_{i=1}^n s(v_i)a_i^Z \right) 
\prod_{j=1}^{m}\cosh \left( \beta || \Phi_j(v)|| \right)
\label{eq:p-unnormalized}
\end{equation}
where $s(v_i)=(-1)^{v_i}\in\{+1,-1\}$ is the eigenvalue of $\sigma^Z_i$ on the
computational-basis state $\ket{v}$, with $v_i\in\{0,1\}$, and the hidden biases and interaction weights are present in the effective field, 
\begin{equation}
    \Phi_j(v) = [\phi_j^X,\phi_j^Y,\phi_j^Z ] \qquad \phi_j^P (v) = b_j^P + \sum_i w_{i,j}^{Z,P} s(v_i)
    \label{eq:field_probability}
\end{equation}
The vector $\Phi_j(v)$, which is a function of the input bitstring, corresponds to the effective field felt by the hidden unit `j' based on the weights of connections and biases, elaborated on in the appendix Section \ref{app:sector}. 
The normalised probability can then be computed as $ p(v)= \widetilde p(v) / \sum_{v'}\widetilde p(v') $.

The closed-form structure in Eq.~\eqref{eq:p-unnormalized} is a defining practical advantage of the sqRBM. It leads to algebraic training equations which makes large system size simulations tractable. An example of these equations is as follows, with respect to the visible biases, $a_i$,
\begin{equation}
    \partial_{a_i} \mathcal{L} = \beta \sum_v q_v \left[  s(v_i) - \sum_v s(v_i) p_v \right]
    \label{eq:a_i_learning}
\end{equation}
The training with respect to the hidden bias and the weights all take a similar form (as given in the section \ref{app:sqRBM}). The only bottleneck in the system remains summing over all possible visible configurations, which scales exponentially with the number of visible units. 

The established expressive-equivalence result in \cite{sqrbm_Demidik} states that for the $XYZ$ hidden operator set,
\begin{equation}
    \sqRBM_{n,m}^{XYZ}\equiv \RBM_{n,3m}
    \label{eq:equivalence}
\end{equation}
when comparing their ability to learn classical visible distributions, with the corresponding models having the same total number of parameters. The present work asks a different question: 

\begin{quote}
    \textit{How much of the visible--hidden connectivity can be removed while retaining a prescribed learning accuracy?}
\end{quote}

\begin{figure*}[ht]
    \centering
    \includegraphics[width=\linewidth]{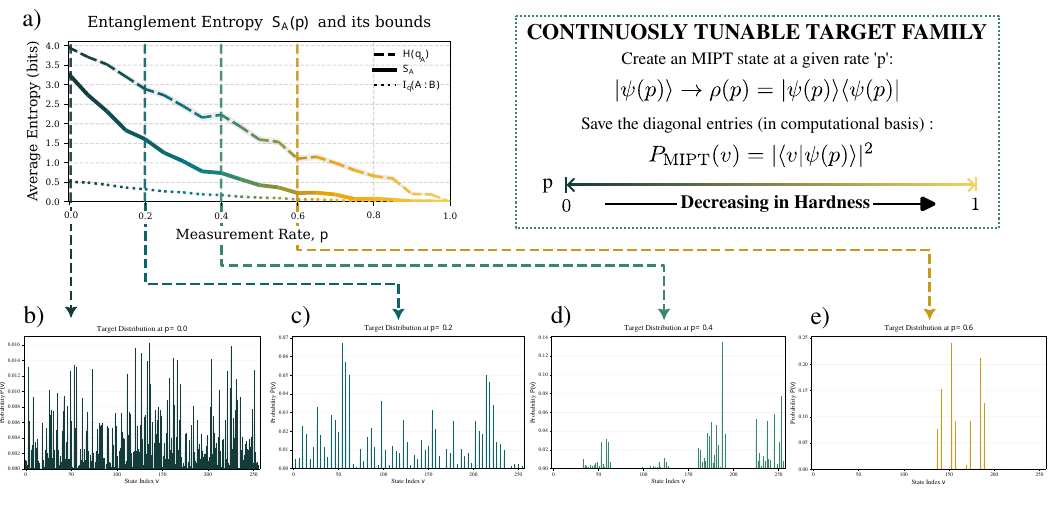}
    \caption{\textbf{Continuously Tunable Target Family (CTTF).} (a) Half-chain entanglement entropy $S_A$ of the monitored-circuit states (solid), with the Shannon entropy $H(q_A)$ of the target restricted to one half (dashed) and the classical mutual information $I_q(A\!:\!B)$ between the two halves (dotted), in bits, averaged over 50 target instances per $p$ (bands: standard error). For every instance, $I_q(A\!:\!B)\le S_A\le H(q_A)$. (b)--(e) Representative target distributions $P_{\mathrm{MIPT}}(v)=|\braket{v|\psi(p)}|^2$ at $p=0,\,0.2,\,0.4,\,0.6$. At $p=0$ the target is spread over nearly all $2^n$ configurations. As $p$ increases, entanglement is reduced and measurements fix about $pn$ output bits, both of which  concentrate it on a few configurations. }
    \label{fig:continuous_distribution}
\end{figure*}

\section{$k$-local qRBM}\label{sec:connectivity}

We now introduce the central architectural restriction, analogous to the FRBM of Ref.~\cite{sarma_frbm}, in which each hidden unit couples only to a few neighbouring visible units.

\begin{definition}[Geometrically $k$-local qRBM]
\label{def:k-local-sqRBM}
Let $C\in\{0,1\}^{n\times m}$ denote the visible--hidden
connectivity matrix, where $C_{ij}=1$ if visible unit `$i$' is
connected to hidden unit `$j$', and $C_{ij}=0$ otherwise. A qRBM is said to be \textbf{geometrically $k$-local} if each hidden unit is connected to exactly $k$ visible units,
\begin{equation}
    \sum_{i=1}^{n} C_{ij}=k,
    \qquad j=1,\ldots,m
    \label{eq:k-local}
\end{equation}
and the corresponding interaction parameters satisfy
\begin{equation*}
    w_{ij}^{Z,P}=0
    \qquad\text{whenever } C_{ij}=0
\end{equation*}

Thus, the connectivity matrix defines a fixed interaction mask,
restricting each hidden unit to a prescribed subset of the visible
units.
\end{definition}

For a one-dimensional periodic arrangement of the visible units, we consider the ``neighbourhood" of hidden unit $j$ as
\begin{equation}
    \Nloc(j) = \left\{ i \in \{1,\ldots, n\}  : d(i,x_j) \leq r \right\}
    \label{eq:local-neighborhood}
\end{equation}

where $r$ is chosen such that $|\Nloc(j)|=k$ and the indices understood to be modulo $n$. Fig. \ref{fig:connectivity_fig_periodic} gives us a graphical understanding of the same. The distance measure $d(i,x_j)$ is described in the appendix \ref{app:logic}. Correspondingly, the connectivity matrix for a periodic arrangement takes the form,
\begin{equation*}
    C_{ij} =
    \begin{cases}
        1, & i\in\mathcal{N}_k(j),\\
        0, & \text{otherwise}
    \end{cases}
\end{equation*}

Let $c_j$ denote the visible unit closest to $j'$, the position of hidden unit $j$ mapped onto the visible ring (Appendix~\ref{app:logic}). For odd $k=2r+1$, the neighbourhood is symmetric about this central unit, $\mathcal{N}_k(j)=\{c_j-r,\ldots,c_j+r\}$ (indices modulo $n$). For even $k=2r$, it contains $c_j$, the $r-1$ units on either side, and one further unit on the side towards which $j'$ lies. When $j'$ coincides with a visible site, this tie is resolved in favour of the lower index.

With this restriction applied on an sqRBM, the field corresponding to a hidden unit in an sqRBM has the following imposition in the sum, 
\begin{equation*}
\Phi_j^P(v)=b_j^P+\sum_{i\in\Nloc(j)}w_{ij}^{Z,P}s(v_i)
\end{equation*}
Importantly, imposing Eq.~\eqref{eq:k-local} does not alter the visible-sector commutation relations in Eq.~\eqref{eq:commutation}. Hence the analytical structure of the sqRBM survives the connectivity restriction.

In terms of the parameter count, the number of interaction parameters is reduced by a factor
\begin{equation}
\frac{N_{\mathrm{int}}(k)}{N_{\mathrm{int}}(n)}=\frac{k}{n}
\label{eq:interaction-reduction_frac}
\end{equation}
 One should note that evaluating Eq.~\eqref{eq:p-unnormalized} over all visible configurations still involves a sum over $2^n$ configurations unless additional structure is exploited. 

Connectivity also matters for implementation on near-term hardware, where each qubit interacts directly with only a few neighbours. Interactions between qubits that are not physically adjacent must be mediated by SWAP gates or other routing operations, which increase the two-qubit gate count and circuit depth and hence the accumulated noise. Reducing the connectivity lowers the number of visible--hidden couplings from $nm$ to $km$ and, with it, the routing required to realise them, as expanded on in Sec.~\ref{sec:cost}. 

\section{Continuously Tunable Target Family}\label{sec:benchmarks}

To quantify the limits of hidden-layer capacity, Demidik \textit{et al.} \cite{sqrbm_Demidik} used four benchmark distributions with qualitatively different structures: Bars and Stripes, Cardinality, $O(n^2)$, and Parity (expanded upon in the Appendix Sec. \ref{app:datasets}). The distributions are supposed to increase in their difficulty of training. However, a stronger test is a \textit{continuously} tunable target family $q_p(v)$, with a parameter $p\in[0,1]$ controlling the interpolation between distributions of harder structures. In this work, we construct such a family of probability distributions with tunable levels of complexity, leveraging the concept of measurement-induced phase transitions (MIPTs).

Measurement-induced phase transitions deal with the phase transition of an evolved monitored state. In an MIPT circuit, the evolved states vary in entanglement structure as the rate or strength of measurements in the quantum circuit is varied. These circuits typically consists of unitary gates interspersed with measurements, where the competition between quantum entanglement generated by the gates and entanglement inhibited via state collapse/measurements determines the resulting entanglement phase. The states produced by these circuit can, thus, exhibit qualitatively different properties depending on the measurement rate.

\begin{figure*}[htbp]
    \centering
    \includegraphics[width=\linewidth]{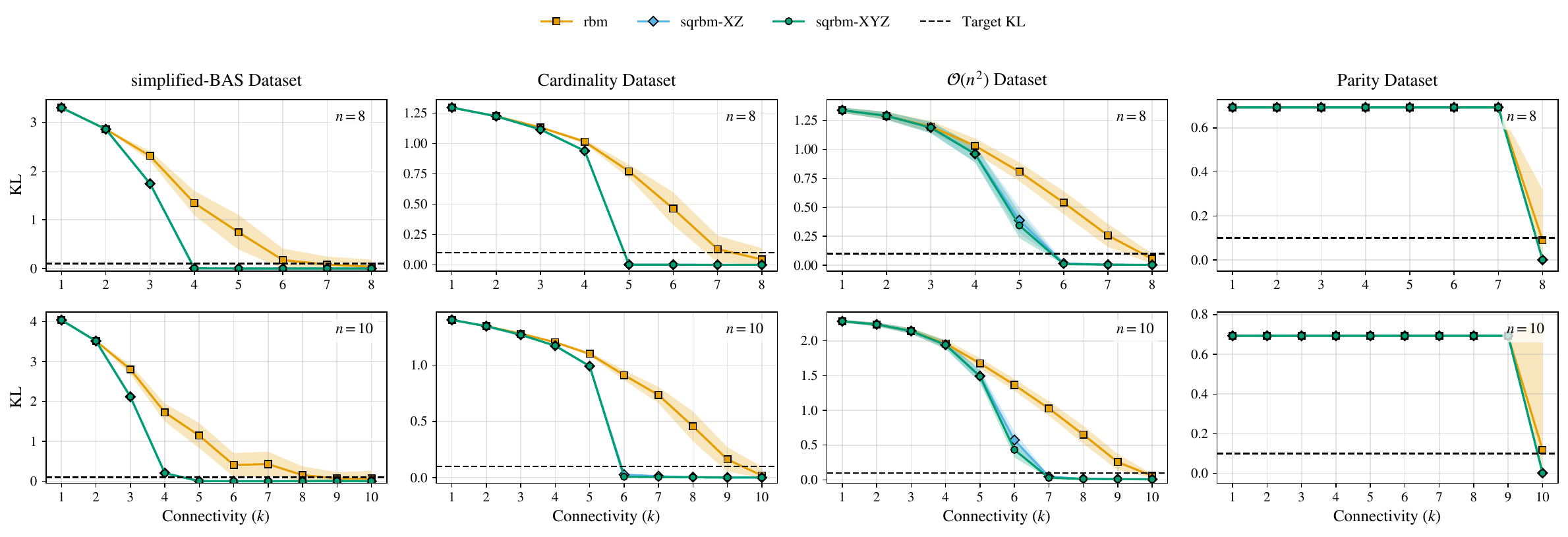}
    \caption{\textbf{Connectivity dependence of learning performance.} Final $\DKL$ versus visible connectivity degree $k$ at fixed hidden-layer capacity $m$ for different hidden sets $\mathcal{W}_h = \{ Z\}, \{ XZ\}, \{ XYZ\}$ demarcated by a square, a diamond, and a circle respectively. The solid line and shaded regions correspond to the mean and standard deviation, respectively, over $200$ random initialisations for each of the three models. For a given $n$, the $m$ is decided using the process defined in Sec.\ref{sec:resource_opt}. The hidden-layer size $m_n$ is calibrated for the dense model and is the same for all three models, so at equal $m$ the sqRBMs carry two ($XZ$) or three ($XYZ$) times as many interaction parameters as the RBM. A stable final $\DKL$ is reached at connectivities well below the dense case $k=n$ for all datasets except parity, for which no $k<n$ suffices (Appendix~\ref{app:parity}).}
    \label{fig:connectivity_dependence}
\end{figure*}

In the low-measurement regime, the output states of an MIPT circuit retain strong quantum correlations and exhibit volume-law entanglement. As the measurement rate increases beyond a critical value, measurements suppress long-range entanglement, driving the system towards an area-law phase. These regimes provide a natural setting for investigating the learning capabilities of a QBM.

In this way, MIPT circuits are able to produce states of continuously varying hardness. If we focus on the probability distribution corresponding to these states in the computational basis, the targets are classical distributions, and entanglement constrains them in two ways. For any bipartition $A|B$ of a pure state measured in the same basis,
\begin{equation}
    I_q(A\!:\!B)\;\le\;S_A\;\le\;H(q_A)
\end{equation}

where $H(q_A)$ is the Shannon entropy of the target restricted to $A$ and $I_q(A\!:\!B)$ the classical mutual information between the two halves. The upper bound holds because the diagonal of a density matrix has at least its von Neumann entropy, while the lower bound is the Holevo bound applied to the ensemble left on $B$ by measuring $A$. Highly entangled states at small $p$ therefore yield broad targets, while weakly entangled states at large $p$ yield targets with weak correlations across any cut, which a locally connected model can capture with fewer couplings. (Fig.~\ref{fig:continuous_distribution}).

One must note, however, that a measurement layer also follows the final layer of gates, implying that roughly $pn$ output bits are deterministic in each target, so the support of $q_p$ shrinks as $p$ grows. The decrease in hardness with $p$, therefore, reflects both the reduction of entanglement and this reduction in the number of free bits. In this work, we do not attempt to separate the two contributions, considering only the decrease in hardness as the central, tunable property.

In essence, we use $p$ as a control parameter and measure the resulting learning difficulty directly, as discussed in Sec.~\ref{sec:results}. By continuously varying the measurement rate, we can construct a family of target states or probability distributions that span different continuous hardness levels. We refer to this as a Continuously Tunable Target Family (CTTF).

\begin{definition}[Continuously Tunable Target Family (CTTF) ]
\label{def:continuously_tunable_target_family}
Let $\mathcal{C}(p)$ be a monitored quantum circuit architecture of the type that exhibits measurement-induced phase transition (MIPT), parameterised by a continuous control variable $p \in [0, 1]$ regulating the measurement rate or strength. The ensemble of generated target probability distributions,
\begin{equation}
\mathcal{F}_P \equiv \left\{ P_p(x) \;\middle|\; p \in [0, 1] \right\} \quad \text{for } x \in \{0, 1\}^n,
\end{equation}
defines a \textbf{continuously tunable target family} if it satisfies the following conditions:
\begin{enumerate}
    \item \textbf{Parametric Continuity:} The state-generation process defines a continuous trajectory of probability distributions $P_p(x)$ over the parameter domain $p \in [0, 1]$.
    
    \item \textbf{Complexity-Tuned Interpolation:} The difficulty of learning $P_p(x)$, measured operationally (e.g.\ by the error of a model of fixed capacity, or by the minimum sufficient connectivity $k^*$), decreases systematically as $p$ increases.
\end{enumerate}

\end{definition}

To generate target probability distributions with continuously variable learning complexity, we construct individual instances from the target family $\mathcal{F}_P$ using the following state-preparation and measurement protocol:

\begin{enumerate}
    \item \textbf{Monitored State Generation:} Prepare an $n$-qubit pure state $\ket{\psi(p)}$ by evolving the computational basis state, $\ket{0}^{\otimes n}$, through $L$ layers of a brickwork circuit of Haar random gates. Each layer of gates is followed by a projective $Z$ measurement of every qubit with probability $p$, including after the final layer. In this paper, we take $L=10n$.

    \item \textbf{Density Matrix Representation:} Express the trajectory-dependent output state as a density operator $\rho(p) = \ket{\psi(p)}\bra{\psi(p)}$.
    \item \textbf{Computational Basis Extraction:} Compute the target probability distribution $P_{\text{MIPT}}(v) \equiv \bra{v} \rho(p) \ket{v} = \vert{}\braket{v \vert{} \psi(p)}\vert{}^2$ over computational basis outcomes $v \in \{0, 1\}^n$.
\end{enumerate}
For a fixed value of $p$, multiple independent target instances may be generated by sampling different circuit realizations and measurement trajectories, similar to MIPT studies. Training and evaluation results can then be averaged across these instances to reduce instance-to-instance fluctuations.

\section{Results}\label{sec:results}

We first fix the hidden-layer size for each target and then vary the connectivity at that
size. Appendix~\ref{app:dense} shows that our dense ($k=n$) implementation reproduces
the benchmark results of Ref.~\cite{sqrbm_Demidik}.

\begin{figure}
    \centering
    \includegraphics[width=0.85\linewidth]{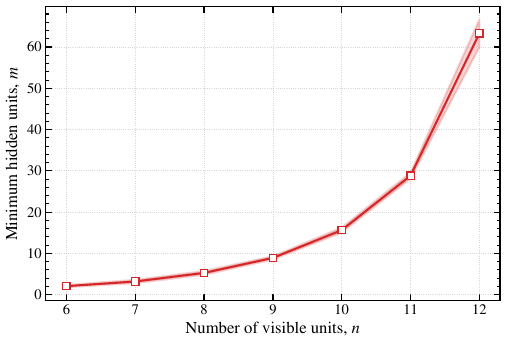}
    \caption{\textbf{Calibration of the hidden layer.} Smallest number of hidden units $m_n$ for which the dense ($k=n$) XYZ-sqRBM reaches $\DKL\leq 0.1$ within 2000 iterations, as a function of $n$, for the CTTF at $p=0$
    (Def.~\ref{def:continuously_tunable_target_family}). The solid line corresponds to mean over 50 target
    instances, while the shaded region represents the standard deviation.}
    \label{fig:n_m_threshold}
\end{figure}

\subsection{Calibration of the hidden layer}\label{sec:resource_opt}

To separate the effect of connectivity from that of model capacity, we fix the number of
hidden units before imposing the connectivity constraint. For each target distribution and each $n$, we take $m_n$ to be the smallest $m$ for which the dense model ($k=n$) reaches $\DKL\le 0.1$ within 2000 training iterations. For the CTTF, the calibration is performed at $p=0$, the hardest end of the family, averaged over 50 target instances (Fig.~\ref{fig:n_m_threshold}). The growth of $m_n$ in Fig.~\ref{fig:n_m_threshold} is consistent with the result of Ref.~\cite{NIPS2011_min_m}, which shows that $m\ge 2^{(n-1)(1-\epsilon)}-1$ hidden units suffice for an RBM to approximate every distribution on $n$ bits to within a fraction $\epsilon$ of the worst-case divergence of the independent model. Figure~\ref{fig:n_m_threshold} numerically shows a comparable exponential growth for a specific family of targets using an sqRBM, at the absolute threshold $\DKL\le0.1$. Every $p>0$ target is therefore trained with the capacity required by the hardest one. The values used for all targets are listed in Table~\ref{tab:m_n}. All results below are obtained at $m=m_n$, and we define the minimum sufficient connectivity at this capacity as
\begin{equation}
    k^*(q;m,\epsilon)\equiv\min\left\{k:\DKL(q\,\|\,p_{k,m})\le\epsilon = 0.1 \right\},
    \label{eq:kstar_m}
\end{equation}
Because $m_n$ is the smallest dense capacity that reaches the threshold, $k^*<n$ means that the target can be learned with fewer couplings than the smallest successful dense model.

\begin{figure*}[htbp]
    \centering
    \includegraphics[width=\linewidth]{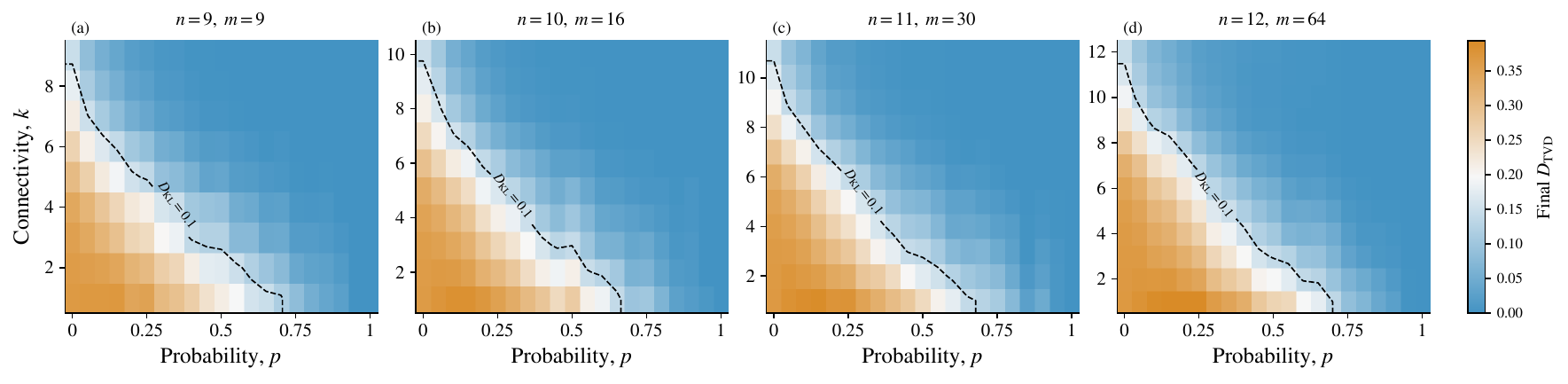}
    \caption{\textbf{Connectivity-hardness phase diagram.} Contour plot of the generative accuracy ($\TVD$) in the space of connectivity degree $k$ and distribution parameter $p$ for the $XYZ$ sqRBM across various system sizes, $n=\{ 9, 10, 11, 12\}$ and their respective $m$ values as per Fig. \ref{fig:n_m_threshold}. The contour represents the minimum sufficient connectivity $k^*(q(p), \epsilon=0.1)$ for the CTTF dataset $q(p)$. The colour scale shows the final $\TVD$, while the dashed contour is drawn at $\DKL=0.1$. The blue region above and to the right of the contour is where all-to-all connections are not required. This region is present at every system size studied ($9\le n\le12$); whether the contour converges to a size-independent curve at larger $n$ remains open.}
    \label{fig:phase_diagram}
\end{figure*}

\subsection{Impact of local connectivity - Discrete Case }

Having optimised the hidden layer dimensions, we investigate the influence of geometric connectivity by restricting each hidden unit to interact with a subset of $k \leq n$ visible units. The remaining variational parameters and optimisation protocols are held fixed to isolate the geometric constraint from capacity-driven effects.

Figure~\ref{fig:connectivity_dependence} illustrates the evolution of the final $\DKL$ as $k$ is continuously tuned from the strongly localised regime ($k \ll n$) to the dense limit ($k = n$) in the target distributions used in Ref. \cite{sqrbm_Demidik}. Target distributions governed primarily by short-range spatial correlations like BAS are well trainable. Surprisingly, however, Cardinality and $\mathcal{O}(n^2)$ which are long-range in nature also reach near-optimal fidelity at values of $k < n$. 

Conversely, the Parity distribution exhibits a sharp degradation in learning performance under any amount of connectivity, requiring all-to-all connectivity $k=n$. However, the plateau at $\DKL\approx0.69$ for all $k<n$ is a representational limit rather than an optimisation artifact. Appendix~\ref{app:parity} shows that no model with $k<n$, for any number of hidden units or hidden operator set, can reach a divergence below $\ln 2$ from the parity distribution, and that this value is attained by the uniform distribution, which is where the trained local models always converge.

These results motivate the fact that dense connectivity is \textit{not universally optimal}. In other words, the operational efficiency of a model is determined by the minimum connectivity required to reach a specified accuracy threshold $\epsilon$, beyond which additional couplings yield diminishing returns. 

\subsection{Impact of local connectivity - Continuous Case }

We now examine continuous families of target distributions $q(p)$ parameterised by a continuous control variable $p$ (e.g., measurement probability) in order to better understand the change in $k^*$ as a function of the ``hardness" of the dataset. Figure~\ref{fig:phase_diagram} presents the resulting connectivity-hardness phase diagram in the $(p, k)$ plane. 

In Fig. \ref{fig:phase_diagram}, the curves for $k^*(p,\epsilon = 0.1)$ have been drawn, which also guarantees $\TVD(k,p) \leq \sqrt{\epsilon/2} \approx 0.22$ for $\epsilon = 0.1$ using Pinsker's inequality in Eq. \ref{eq:pinskers}. It is clear that in the volume-law entangled regime, the required connectivity $k^*(p \ll 1,\epsilon)$ is quite high, nearing its maximum value of $k = n$, while at $p=0.6 $ -- $0.7$, $k=1$ suffices to learn the distribution up to the given threshold value of $\epsilon$. This is clear numerical evidence of the abilities of a k-local QBM, and supports our central thesis that the connectivity $k$ of a QBM should be chosen according to the target.   

\subsection{Parameter and hardware cost}\label{sec:cost}

We further motivate the requirement of reduced connectivity using parameter reduction, and ease of hardware runs. For an $XYZ$ sqRBM, each visible-hidden coupling carries three parameters $w^{Z,P}_{ij}$, so reducing the connectivity from $k$ to $k'$ removes $N_k - N_{k'} = 3m(k - k')$ interaction parameters. Since $m_n$ is the smallest hidden layer for which the dense model reaches the threshold (Sec.~\ref{sec:resource_opt}), every dense model with fewer hidden units fails it. Whenever a connectivity $k_0<n$ still reaches $\DKL\le 0.1$ at $m_n$ (Fig.~\ref{fig:connectivity_dependence}), the local model therefore matches the smallest successful dense model with $3m_n(n-k_0)$ fewer interaction parameters.

\begin{figure}[t]
    \centering
    \includegraphics[width=0.95\linewidth]{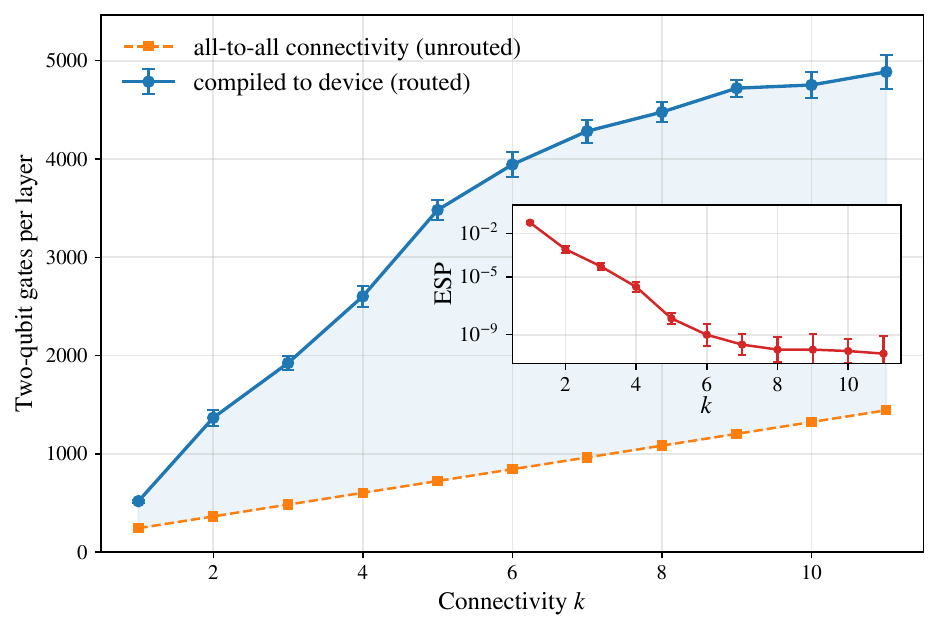}
    \caption{\textbf{Hardware cost of thermal-state preparation versus connectivity.} Two-qubit (CZ) gate count of one layer of a thermofield-double (TFD) circuit that prepares the Gibbs state of a $k$-local XYZ sqRBM with $n=11$, $m=30$ (82 qubits including the purifying bath). The circles show the mean and standard deviation over 20 transpiler seeds for the IBM Heron device \texttt{FakeMarrakesh}, and the squares the same circuit compiled with all-to-all qubit connectivity, so that the shaded gap is the routing (SWAP) overhead imposed by the device. The inset shows the estimated success probability (ESP) of the compiled layer. Reducing the connectivity from $k=n$ to $k=1$ lowers the gate count ninefold and raises the ESP by about nine orders of magnitude. More details are provided in Appendix~\ref{app:hardware}.}
  \label{fig:hardware}
\end{figure}

On hardware, the relevant cost is the number of two-qubit gates since each one, including those inserted by routing, adds error (Appendix~\ref{app:hardware}). Figure~\ref{fig:hardware} shows this cost for one layer of a Gibbs-state preparation circuit for the $n=11$, $m=30$ model of the CTTF results, compiled to an IBM heavy-hex device. On a device with all-to-all qubit connectivity, where no routing is needed, the gate count would grow linearly with $k$. On the heavy-hex device, however, routing dominates, accounting for roughly three-quarters of all two-qubit gates at every $k\ge 2$. The difference between those two is the overhead imposed on the preparation because of the device.

The routed count rises steeply up to $k\approx 5$ and grows more slowly thereafter. To translate this into a noise cost, we use the estimated success probability (ESP), the probability that the compiled layer runs without a single gate or readout error, computed as the product of $(1-\varepsilon_o)$ over all operations $o$ from the device calibration data. The ESP falls rapidly with $k$ and levels off for $k\gtrsim 7$. The savings are therefore concentrated at lower $k$'s. Reducing the connectivity from $k=n$ to $k=3$ more than halves the gate count and raises the ESP by about six orders of magnitude, while $k=1$ lowers the count ninefold and raises the ESP by about nine orders of magnitude.

For these reasons, dense models ($k=n$) are frequently suboptimal from an engineering perspective, since a local topology often reaches the same target precision with fewer parameters and far fewer two-qubit gates, and the hardware gain is largest for targets with small $k^*$.

\subsection{Direct Comparison to Classical Connectivity}
\begin{figure}
    \centering
    \includegraphics[width = \linewidth]{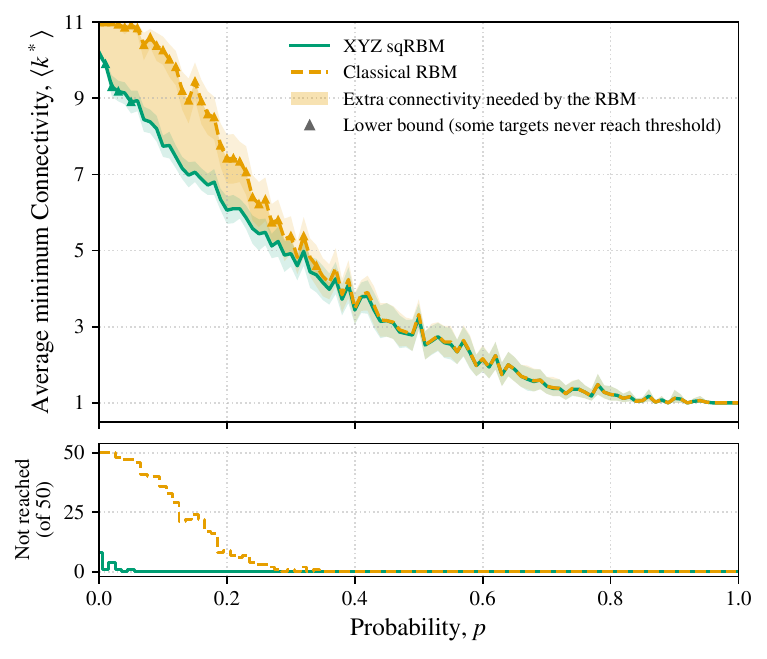}
    \caption{\textbf{Quantum vs classical connectivity.} (a) Average minimum sufficient connectivity $\langle k^*\rangle$ over 50 target instances at each $p$, for the XYZ sqRBM and the classical RBM ($n=10$, $m=16$, same mask). The bands correspond to the 95\% bootstrap intervals, and the shaded region extra connectivity required by the RBM. The triangles denote the fact that some targets never reach $\DKL\le 0.1$, which are counted as $k^*=n+1$ so that the average is a lower bound for those instances. The essential observation here is that for the hardest problems, an sqRBM needs less connectivity and is more likely to reach the threshold $\DKL$. (b) Number of targets that never reach the threshold.}
    \label{fig:q_vs_c_connectivity}
\end{figure}

As discussed previously, a locality of connection has been explored in RBM literature. Since the central question of this work is how the same constraint affects the quantum analogue, Fig.~\ref{fig:q_vs_c_connectivity} compares a $k$-local XYZ sqRBM with a $k$-local RBM on the CTTF. Both models have the same numbers of visible and hidden units ($n=10$, $m=16$) and the same connectivity mask, and therefore the same hardware footprint: the same qubits and the same couplings per hidden unit. They do not, however, have the same number of parameters. Each visible-to-hidden coupling of the XYZ sqRBM carries three weights, $w^{Z,P}_{ij}$ with $P\in\{X,Y,Z\}$, against one for the RBM, so at equal $k$ the sqRBM has $3mk$ interaction parameters and the RBM $mk$. By Eq.~\eqref{eq:equivalence}, a parameter-matched classical model would be an RBM with $3m$ hidden units, which requires three times as many hidden qubits. The comparison in Fig.~\ref{fig:q_vs_c_connectivity} therefore asks what each model achieves under the same physical constraint, not with the same number of parameters.

For each $p$, Fig.~\ref{fig:q_vs_c_connectivity} shows the average minimum connectivity, $\langle k^* \rangle$ over 50 different instances of the CTTF at a given $p$ to achieve a $\DKL \leq 0.1$. In case a Boltzmann Machine is unable to achieve that target, the point is marked with a triangle, and for book-keeping purposes, the averaging uses $k = n+1$, implying that the solid line with triangles is a lower bound. It is clear to see that the quantum alternative of an RBM is consistently able to achieve the target $\DKL$ at lower connectivity, up till $p\approx 0.4$, after which the two models do effectively the same. We further show the number of instances where a system is unable to reach the target. Here as well the quantum alternative does much better, with almost all classical instances of training failing at the hardest problems, only catching up to the sqRBM at $p\approx 0.3$. All of this points to the conclusion that the effects of connectivity is more prominent in the quantum case. 

This comparison, however, should not be read as a quantum advantage, as this comparison does not match the number of parameters, similar to what is done in Ref.~\cite{sqrbm_Demidik}. The result shown here is a statement about resources per qubit and per physical coupling, which is the relevant currency on hardware with a limited number of qubits.

This reduction in required connectivity comes in addition to the hardware advantage of reduced connectivity discussed in Sec.~\ref{sec:cost}. For a fixed number of qubits and couplings, quantum hidden units allow a target to be learned with a less connected architecture as compared to their classical versions, and do so in a way that is advantageous to their physical implementation. Thus, connectivity is a very strong, hitherto underestimated resource of a QBM. 
\section{Discussion and Outlook}
\label{sec:discussion}
 
We have studied visible-hidden connectivity as an architectural resource of quantum Boltzmann machines. As a tractable testbed we use the semi-quantum RBM, whose commuting visible sector keeps output probabilities and gradients in closed form. Restricting each hidden unit to $k$ visible units reduces the number of interaction parameters from $3nm$ to $3km$. In this work, we ask how much of this connectivity is actually required given a target, which we quantify using the minimum sufficient connectivity $k^*(q;m,\epsilon)$ at $\DKL\le\epsilon=0.1$.

For the benchmarks of Ref.~\cite{sqrbm_Demidik}, $k^*$ lies well below $n$ for bars-and-stripes, cardinality and $\mathcal{O}(n^2)$ (Fig.~\ref{fig:connectivity_dependence}). Parity, by contrast, requires $k=n$, which we show to be a representational limit of the Parity distribution, as seen in Appendix \ref{app:parity}. In order to test this hypothesis over a continuously tunable hardness level, we introduce the Continuously Tunable Target Family, where the continuous parameter $p$ decides the hardness of the task at hand. For the CTTF, $k^*$ decreases from $k^* \approx n$ at $p=0$ to $k^* = 1$ at $p=0.6-0.7$ for $k^*(q;m,\epsilon=0.1) $ (as seen in Fig.~\ref{fig:phase_diagram}).
 
These results have a simple structural origin. The hidden units mediate all correlations between visible units, so the log-probability of a $k$-local model is a sum of terms, each supported on a single neighbourhood $\mathcal{N}_k(j)$. Consequently, the model is exactly conditionally independent across any separator its neighbourhoods cannot bridge.  Together, the hidden operator set $\Wh$, the number of hidden units $m$ and the connectivity $k$ span the design space of the model, and $k^*$ characterises the last of these for a given target.
 
Several limitations remain. The connectivity considered here is geometric and relies on a one-dimensional ordering of the visible units. A random graph with the same number of edges but no geometric structure behaves differently, and which arrangement is preferable depends on the target (Appendix~\ref{app:random}). Further, a final KL divergence above the threshold after finite training does not by itself establish a representational limit, but is evidence towards numerical abilities. Our visible system sizes ($n\le 12$) are too small to show a sharp measurement-induced transition, so the MIPT family serves here as a tunable source of targets rather than as a probe of critical behaviour. Finally, the hardware analysis counts two-qubit gates and the estimated success probability per preparation layer. It does not establish an end-to-end quantum advantage, since Gibbs-state preparation, sampling and classical post-processing remain relevant costs~\cite{qbm_BP}. 
\vspace{0.5cm}

These limitations point to natural extensions. One is to move to higher-dimensional lattices. Another is to learn the connectivity rather than fix it, for instance through a group-lasso penalty $\lambda\sum_{ij}\|\mathbf{w}_{ij}\|_2$ with $\mathbf{w}_{ij}=(w^{Z,P}_{ij})_{P\in\Wh}$, which makes architecture selection part of training. More broadly, our results suggest that quantum generative models should be characterised not only by their Hilbert-space structure and parameter count, but also by the geometry of their interaction graph. The minimum sufficient connectivity provides a target-dependent way to do so.

\section*{Data and code availability}
The complete code used in the preparation of all applicable figures in this manuscript can be found using Ref. \cite{Verma2026_klocalsqrbm}. The same can generate all the necessary data. 

\section*{Acknowledgments}
H.V. acknowledges fellowship support from IISER Kolkata. S.D. acknowledges the financial support from Anusandhan National Research Foundation (ANRF) under the MATRICS scheme (Grant No. [ANRF/ARGM/2025/002511/TS]); Ministry of Education, Government of India under the SPARC program (Project Code: [SPARC/2025-2026/P4086]) and National Quantum Mission under Quantum Algorithms Technical Group (TPN No.: 136428). The research of S.D. is supported partly by the International Centre for Theoretical Sciences (ICTS), Bengaluru through their Associateship Programmes. Further, we recognise the support provided by the Kepler and Lilavati Computing facility, maintained by the Department of Physical Sciences, IISER Kolkata, for various computational needs. We acknowledge the usage of AI in helping edit the manuscript and in the preparation of Figs.\ref{fig:qrbm-to-local} and \ref{fig:q_vs_c_connectivity}. Claude Opus 5.5 was used to refine the proof of Prop.~\ref{prop:parity}, and the hardware-cost simulation. The final version of the manuscript, code and figures have been rigorously verified by the authors. 

\onecolumngrid

\vspace{1.5ex}
\noindent{\color{gray}\rule{\linewidth}{0.6pt}}

\vspace{1.5ex}

\appendix

\section{Semi-Quantum Restricted Boltzmann Machine (sqRBM)} \label{app:sqRBM}
In this section, we review the theory behind a Semi-Quantum Restricted Boltzmann Machine (sqRBM), as described in M. Demidik \textit{et al.} \cite{sqrbm_Demidik}. In an sqRBM, the central restriction thrust upon a regular qRBM is that the visible qubits are only allowed to be classical, while the hidden units can be fully quantum. This restriction enables the efficient training of non-commuting terms in the subspace of hidden units. The practical way of doing this is by creating a Hamiltonian which can only be diagonal in the visible units, i.e. made of Pauli Z and identity terms, while the hidden units can be made of any Pauli set operator.  

When such qRBMs are trained using KL divergence or Quantum Relative Entropy (QRE), it is necessary to compute terms of the form $\partial_{\theta_i}  p_{\mathbf{\theta(v)}}$, where $p_\theta(v)$ is the probability distribution generated by the QBM parameterised by $\mathbf{\theta} = [\theta_1, \theta_2 \cdots ]$ such that Hamiltonian is of the form $H = \sum_k \theta_k H_k$,. In general, this distribution can be found by 
\[p_\theta (v)  = \Tr [\Pi_v e^{-\beta H}]\]
Therefore, when taking its derivative, one will need
\[\partial_{\theta_i} \left( \Tr [\Pi_v e^{-\beta H}] \right) = \Tr \left[ \Pi_v \; \partial_{\theta_i} e^{-\beta H}\right]\]
arising from the derivative of the loss function.  The derivative of the exponential of $H$ can be shown to be of the form
\begin{equation}
    \partial_{\theta_i} e^{-\beta H} = e^{-\beta H} \left(
    -\beta H_i -\frac{\beta^2}{2} [H, H_i] - \frac{\beta^3}{6} [H, [H, H_i]] + \dots \right) 
\end{equation}

Since the visible units of an sqRBM are classical and, hence, represented by operators diagonal in the computational basis, the visible-space projector $\Pi_v$ will commute with the whole Hamiltonian, $[\Pi_v, H] = 0$. In this case, the second term in the above equation goes to 0. 

\begin{align*}
    \Tr \left[ \Pi_v e^{-\beta H} [H, H_i]\right] & = \Tr \left[  
    \Pi_v e^{-\beta H} HH_i \right] - \Tr \left[  
    \Pi_v e^{-\beta H} H_i  H\right] \\ 
    & = \Tr \left[H \Pi_v e^{-\beta H} H_i \right] - \Tr \left[  
    \Pi_v e^{-\beta H} H_i  H\right] \\ 
    & = \Tr \left[\Pi_v e^{-\beta H} H_i H\right] - \Tr \left[  
    \Pi_v e^{-\beta H} H_i  H\right] \\
    &= 0
\end{align*}
with the second step using the fact that $H$ commutes with $e^{-\beta H}$ and $\Pi_v$, and the third step using the cyclic property of the trace operation. This would also imply that further terms would be truncated. Given this truncation of an infinite series, it is clear how important the diagonal nature of the visible units is. Further, if one consider a \textit{restricted} form of such a ``semi-quantum BM", it is possible to find the analytical form of the output probabilities as well as their gradient descent learning rules. 

The closed-form expression of the probability is given in the main text in Eq. \ref{eq:p-unnormalized}. To derive it one needs to consider 
\[ \tilde{p}(v) = \Tr [\Pi_v e^{-\beta H} ] \]
Let us consider a $n=m =1$ system for ease of calculation. For an XZ - sqRBM (i.e., one where $\mathcal{W}_h =\{ X,Z\}$), we can write 
\begin{equation*}
H = 
\begin{bmatrix}
    a_1^Z + b_1^Z + w_{1,1}^{Z,Z} & b_1^X + w_{1,1}^{ZX} & 0 &0  \\
    b_1^X + w_{1,1}^{ZX} & a_1^Z - b_1^Z - w_{1,1}^{Z,Z} &0 &0 \\
    0 & 0 & -a_1^Z + b_1^Z - w_{1,1}^{Z,Z} & b_1^X - w_{1,1}^{ZX}  \\
        0 & 0  & b_1^X - w_{1,1}^{ZX} & -a_1^Z - b_1^Z - w_{1,1}^{Z,Z} 
\end{bmatrix}
\end{equation*}
For a given visible configurations $v = [i] \quad i \in \{0,1\}$. The projector $\Pi_v = \ket{v}\bra{v} \otimes \mathrm{I}_h$. Using the above we can get the following for $v = \left\{ 0 , 1 \right\}$.  
\begin{align*}
    \tilde{p}(0)&= e^{-\beta a_1^Z} 2\cosh \left(\beta \sqrt{(b_1^Z +w_{1,1}^{ZZ})^2 + (b_1^X +w_{1,1}^{ZX})^2} \right ) \\ 
    \tilde{p}(1)&= e^{\beta a_1^Z} 2\cosh \left(\beta \sqrt{(b_1^Z -w_{1,1}^{ZZ})^2 + (b_1^X - w_{1,1}^{ZX})^2} \right )
\end{align*}
In these expressions, it is clear that a negative sign presents itself in the visible parts when $v=1$. This corresponds to the eigenvalue of the $\sigma^Z$ vector acting on the visible qubit. Therefore, a sign of $s(v_i)$ is accumulated for every $i$-th visible qubit with $s(v_i)=(-1)^{v_i}\in\{+1,-1\}$. To generalise this to an $n,m$ XYZ sqRBM, one can define the field, as done in the main text in Eq. \ref{eq:field_probability}. Doing so, we generalise to 
\begin{equation}
\widetilde p(v)=\exp \left(-\beta \sum_{i=1}^n s(v_i)a_i^Z \right) 
\prod_{j=1}^{m}\cosh \left( \beta || \Phi_j(v)|| \right)
\label{eq:app_p-unnormalized}
\end{equation}
Note, the factor of two is taken care of in the normalisation of the probability, 
\[ p(v) = \frac{\tilde{p}(v)}{Z}\]
With a negative log likelihood or KL divergence as the loss function, 
\[\partial_{\theta_i} \mathcal{L} = -\partial_{\theta_i} \left( \sum_v q_v \log p_v(\theta) \right)\]
Computing the derivative of the loss with respect to the Hamiltonian coefficients: $a_i^Z\; , \; b_j^P \; , \; w_{ij}^{ZP}$, one gets the following learning equations: 
\begin{equation}
    \partial_{a_i} \mathcal{L} = \beta \sum_v q_v \left[ s(v_i) - \sum_v s(v_i) p_v \right]
    \label{eq:app_a_i_learning}
\end{equation}
\begin{equation}
    \partial_{b^P_j} \mathcal{L} = -\beta \sum_v q_v \left[ \frac{\phi_j^P (v)}{\lVert \Phi_j(v) \rVert} \tanh (\beta \lVert \Phi_j(v) \rVert ) - \sum_v  \frac{\phi_j^P (v)}{\lVert \Phi_j(v) \rVert} \tanh (\beta \lVert \Phi_j(v) \rVert ) p_v\right]
    \label{eq:a_j_learning}
\end{equation}
\begin{equation}
    \partial_{w^{Z,P}_{i,j}} \mathcal{L}
    = -\beta \sum_v q_v
    \left[
    \begin{aligned}
        & s(v_i)\frac{\phi_j^P(v)}{\lVert \Phi_j(v) \rVert}
        \tanh(\beta \lVert \Phi_j(v) \rVert) \\
        &- \sum_v s(v_i)
        \frac{\phi_j^P(v)}{\lVert \Phi_j(v) \rVert}
        \tanh(\beta \lVert \Phi_j(v) \rVert)p_v
    \end{aligned}
    \right]
    \label{eq:w_ij_learning}
\end{equation}

\section{Benchmarking Datasets} \label{app:datasets}
In Demidik \textit{et al.} \cite{sqrbm_Demidik}, they use the following four datasets to benchmark the capabilities of an sqRBM, with an increasing amount of hardness. We use the same four datasets to benchmark the effect of connectivity on an sqRBM.

\begin{itemize}
    \item \textbf{Simplified B.A.S Dataset:} The simplified `Bars and Stripes' dataset is a standard test dataset for many machine learning purposes. In this case, we define it as a uniform probability over the valid bars and stripe patterns in a $2 \times n/2$ grid. In the simplified version, this corresponds to one full row or column. Uniformity implies that all valid patterns are given the same probability. For this version of BAS, 
    \[ |D_n| = n/2 + 2\] 
    and thus 
    \[p(v) = \frac{2}{n+4}\]
    \item \textbf{Cardinality Dataset:} An n-bit uniform probability distribution which correspond to the bitstrings with $n/2$ cardinality, i.e.
    \[ D_n = \left\{ x \in \{ 0,1\}^n \mid \sum_{i=1}^n x_i  =n/2\right\}\]
    This implies that there are 
    \[ |D_n| = 
    \begin{pmatrix}
        n \\
        n/2
    \end{pmatrix} = \frac{n!}{(n/2)! (n/2)!}\]

    \item $\mathbf{\mathcal{O}(n^2)} $ \textbf{Dataset: } A simple uniform  over $n^2$ of the possible $2^n$ bitstrings. A random number generator is used to choose $n^2$ instances, each of which are assigned $p(v) = 1/n^2$. 
    
    \item \textbf{Parity Dataset: }A uniform dataset over n-bits which correspond to the bitstrings that have even parity, 
    \[ D_n = \left\{ x \in \{ 0,1\}^n \mid \sum_{i=1}^n x_i  =0 \; (\text{mod } 2)\right\}\]
    Since half of the possible bitstrings will thus have an even parity, $|D_n| = 2^{n-1}$
\end{itemize}

\section{Explicit local-sector form}\label{app:sector}
Consider the Hamiltonian in eq. \ref{eq:sqrbm-H}. It can be reformulated to this form, 
\[H = \sum_{i=1}^n a_i \sigma_i^Z + \sum_{j=1}^m \sum_{P \in \mathcal{W}_h} \left( b_j^P + \sum_{i=1}^n w_{i,j}^{Z, P} \sigma_i^Z\right) \sigma_j^P\]
The second term thus may correspond to an effective field term. For a fixed visible sector, the above equation becomes a set of independent one-qubit hidden Hamiltonians, where for a given visible unit configuration $v = (v_1, v_2, \cdots v_n)$ and $v_i \in \left\{ 0,1\right\}$, 
\begin{equation}
    H(v)=E_v+\sum_j\boldsymbol\Phi_j(v)\cdot\boldsymbol\sigma_j,
\end{equation}
where, $E_v = \sum_{i=1}^n s(v_i) a_i^Z$ and  $\Phi_j^P(v)=b_j^P+\sum_{i=1}^nw_{ij}^{Z,P}s(v_i)$. This implies that each individual visible configuration goes through an independent effective field $\vec{\Phi}_j(v)$. 

Further, based on the commutation relation in eq. \ref{eq:commutation}, namely $[H, \sigma_i^Z] = 0$, we can find the structure of the thermal density matrix, 
\[\rho = \exp(-\beta H) = \sum_{k=0}^{\infty}\frac{(-\beta)^k}{k!}H^k\]
Thus, if $\sigma_i^Z$ commutes with the Hamiltonian, it also commutes with the density matrix. To find how this density matrix is structured, let us consider the following expectation value over two distinct bitstring configurations $v, v'$ in order to find the off diagonal terms. 
\begin{align*}
    \bra{v'}[\rho, \sigma_i^Z]\ket{v} &= 0 \\
    \bra{v'}\rho\sigma_i^Z\ket{v} - \bra{v'}\sigma_i^Z \rho\ket{v} &= 0 \\
    s(v_i) \; \bra{v'}\rho\ket{v} - s(v'_i) \;\bra{v'}\rho\ket{v} &= 0 \\
    (s(v_i)-s(v'_i)) \bra{v'}\rho\ket{v} &= 0
\end{align*}
Since by definition $v$ and $v'$ are different bitstrings, there must exist a position $i$ where the signs are different. Thus, we get \[\bra{v'}\rho\ket{v} = 0\], i.e., the density matrix is diagonal in the visible units. Therefore, we can write 
\begin{equation}
    \rho(\mathbf{\theta}) = \sum_v \ket{v}\bra{v} \otimes \rho_h(\mathbf{\theta}, v)
\end{equation}
and so the density matrix of the sqRBM has a structure where we have $2^n$ number of block diagonal density matrices of dimension $2^m \times 2^m$, staying in the disconnected picture.

\section{Measurement Induced Phase Transition}
Measurement-Induced Phase Transitions (MIPTs) are dynamical phase transitions in monitored quantum many-body systems, characterised by a qualitative change in the entanglement structure of the quantum state as the rate of measurement is varied. In particular, a competition between unitary evolution, which typically generates entanglement, and measurements, which can suppress entanglement, gives rise to distinct dynamical phases. In one spatial dimension, these phases are commonly distinguished by the scaling of the half-chain Von Neumann entanglement entropy with system size $L$.

For a bipartition of the system into two subsystems, $A$ and $B$, the Von Neumann entanglement entropy is defined as
\begin{equation}
    S_A = -\mathrm{Tr}(\rho_A \log \rho_A),
    \qquad
    \rho_A = \mathrm{Tr}_B(\rho),
\end{equation}
where $\rho$ is the state of the full system and $\rho_A$ is the reduced density matrix of subsystem $A$. For a pure global state, $S_A$ quantifies the entanglement between $A$ and $B$. In a one-dimensional chain, the measurement-induced transition is characterised by the following scaling behaviour of the half-chain entanglement entropy,
\begin{equation}
    S(L) \sim
    \begin{cases}
        L, & p < p_c, \quad \text{i.e., Volume Law}\\
        \log L, & p = p_c, \quad \text{i.e., Critical Law}\\ 
        \mathrm{const.}, & p > p_c, \quad \text{i.e., Area Law}
    \end{cases}
    \label{eq:mipt_scaling}
\end{equation}
where $p$ denotes the measurement probability per qubit per measurement layer and $p_c$ is the critical measurement probability.

\subsection{Circuit construction.}
A standard approach to studying MIPTs is to evolve an initial quantum state through a monitored quantum circuit consisting of alternating unitary and measurement layers. Each layer contains the following two operations:

\begin{enumerate}
    \item \textbf{Unitary evolution.}
    A unitary circuit is applied to generate entanglement and scramble information to the various degrees of freedom. A common choice is a brickwork circuit comprising alternating layers of nearest-neighbour two-qubit gates. These gates may be sampled independently from the Haar measure or selected from other ensembles, such as the Clifford group. 
    
    \item \textbf{Stochastic measurements.}
    Following unitary evolution, each qubit is independently selected for measurement with probability $p$. For projective measurements in the computational basis, a measured qubit is projected onto the corresponding measurement outcome, conditioned on which the post-measurement state is updated. This process usually reduces entanglement between the measured qubit and the rest of the system. Repeated measurements can therefore inhibit the accumulation of entanglement generated by the unitary dynamics.
\end{enumerate}

The competition between these two processes gives rise to the MIPT. At low measurement probabilities, unitary evolution can generate entanglement faster than measurements suppress it, leading to a volume-law entangled phase. Conversely, at sufficiently high measurement probabilities, repeated measurements inhibit the formation of long-range entanglement, resulting in an area-law entangled phase. At the critical probability $p_c$, the system undergoes a transition between these two regimes.

\subsection{Application to the Continuously Tunable Target Family.}
The tunability of the measurement probability provides a natural mechanism for constructing families of quantum states with different entanglement structures, and thus ``hardness" of reproduction. In particular, we exploit the measurement probability $p$ as a control parameter in the construction of the Continuously Tunable Target Family (CTTF).

By varying $p$, one can interpolate between regimes in which unitary dynamics dominate and generate highly entangled states and regimes in which repeated measurements suppress entanglement and favour states with more localised correlations. Thus, $p$ provides a physically motivated parameter for controlling the entanglement and the spread of the target distributions used in our study.

Although the MIPT is conventionally identified through the asymptotic scaling of entanglement entropy, the measurement probability can also be used as a practical control parameter for finite-size systems. In this setting, the resulting states need not exhibit a sharp phase transition; rather, varying $p$ can generate a continuous family of target states with different degrees of entanglement and correlation. The CTTF therefore uses the measurement probability to systematically vary the entanglement structure of the target states, enabling the investigation of learning performance across different correlation regimes.

One should note, however, that the target probability distributions themselves should not be averaged to construct a single training dataset. Such an averaging procedure produces a mixture over distinct monitored trajectories and may alter the correlation and entanglement structure of the individual targets, potentially obscuring the area-law or volume-law character associated with a particular trajectory. Instead, each realization should be treated as an independent target instance, with performance metrics averaged only after training and evaluation have been performed separately.

\section{Connectivity Definition and Logic} \label{app:logic}
\begin{figure}
    \centering
    \includegraphics[width=0.35\linewidth]{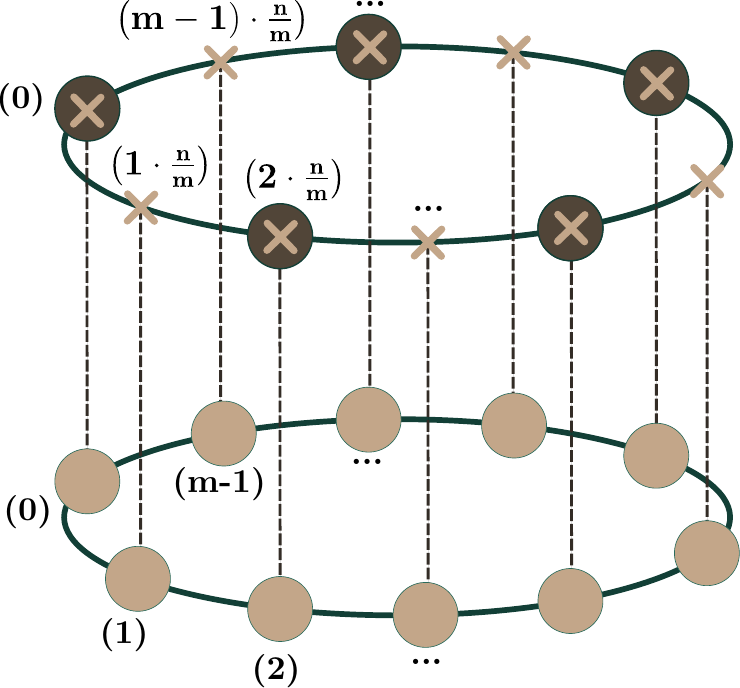}
    \caption{\textbf{Distance Measure for connectivity.} In order to find the `` $k$ - nearest neighbours" of a given hidden unit, we consider the following process. In this graphic, we consider the top layer to be the visible layer, and the bottom one to be the hidden. Considering the fact that usually $n \neq m$, we scale the hidden units to the same 1D periodic lattice as the visible units using the factor $n/m$, marked in the light crosses. After this, it is a simple L1 norm of all the visible units to decide which falls in the k-nearest neighbourhood. In case there is a tie in the distance, the lower index is preferred. }
    \label{fig:distance_process}
\end{figure}
To define connectivity and the neighbourhood of visible units that eventually end up being connected to a given hidden unit, we need to first understand the ordering of the two subsystems. For now, we consider the periodic boundary condition case, where we treat the two subsystems as two rings in a ladder-like system as seen in Fig. \ref{fig:connectivity_fig_periodic}. In general, the number of visible and hidden units are not the same in a given setup, usually with $m>n$. In this case, the ordering of the  two rings becomes important to clarify. We take the upper ring to have $n$ equally-spaced lattice points, which we number $\{0, 1, \cdots , n-1\}$. The lower ring, corresponding to the hidden units, will be allowed to have a non-integer positions so that we can define the sense of distance, as seen in Fig. \ref{fig:distance_process}. We scale each point in the lower ring as
\begin{equation}
    j' = j \cdot \frac{n}{m}
    \label{eq:hidden_rescaling}
\end{equation}

The distance between any visible unit $i$ and a hidden unit $j$ is defined by the L1 norm
\begin{equation}
    d(i,j) = \mathrm{min}\left(\;|i-j'|, n-|i-j'|\; \right) 
    \label{eq:distance}
\end{equation}

In order to define the nearest-k neighbours, we simply iterate over all possible visible units given a hidden unit $j$, whose rescaled $j'$ is found beforehand, and find the $k$ lowest distance $i$'s. In case there are more than one visible units with the same distance which straddle $k$ boundary, we give precedence to the lowest index. Figure \ref{fig:distance_process} describes how this distance is handled.

\section{Dense-connectivity baseline} \label{app:dense}

To establish a comparative baseline, we first benchmark our implementation against the dense-connectivity results reported by Demidik \textit{et al.}~\cite{sqrbm_Demidik}. Specifically, we evaluate the generative performance of classical Restricted Boltzmann Machines (RBMs), and the sqRBMs with $W_h = \{ X,Z \}$ and $\{ X,Y,Z \}$, as a function of hidden-layer capacity $m$. We benchmark these architectures across four standard probability distributions exhibiting distinct correlation structures: Bars-and-Stripes (BAS), cardinality-constrained distributions, the $\mathcal{O}(n^2)$ distribution, and Parity. Performance is quantified using the Total Variation Distance ($\TVD$) between the empirical target distribution $q$ and the model distribution $p$.

\begin{figure}
    \centering
    \includegraphics[width=\linewidth]{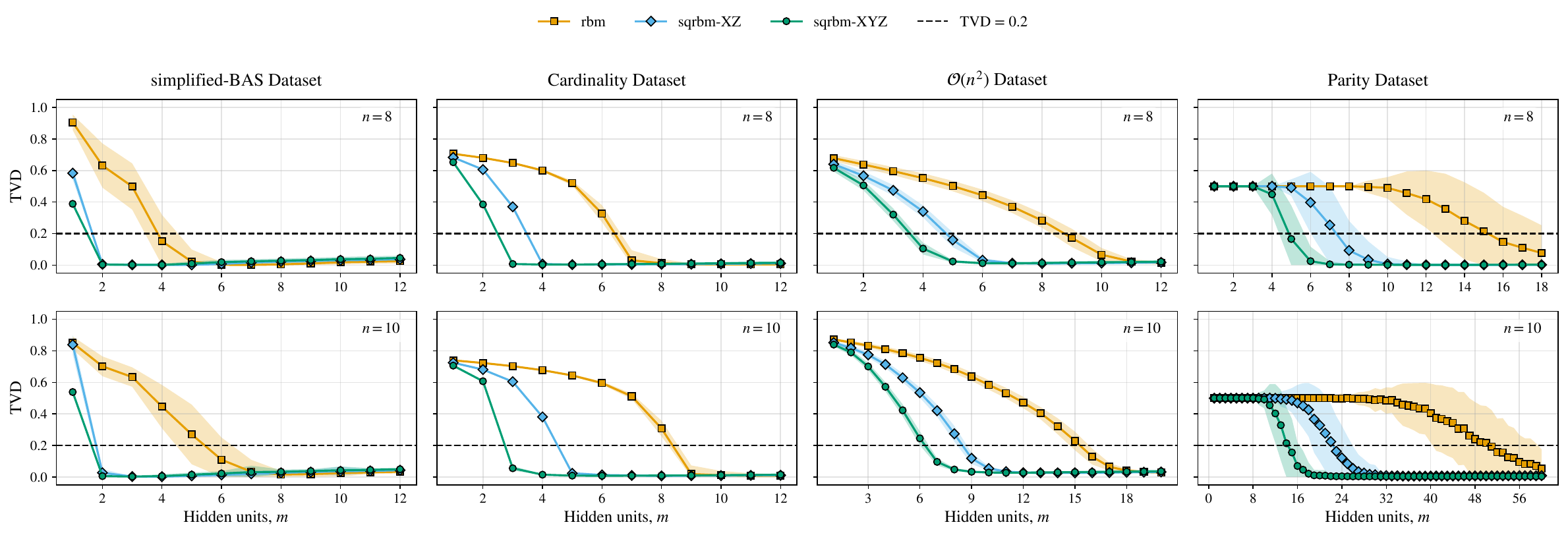}
    \caption{\textbf{Generative performance of dense architectures.} Final Total Variation Distance ($\TVD$) achieved as a function of hidden-layer size $m$ for classical, $XZ$, and $XYZ$ sqRBMs across standard benchmark distributions (BAS, cardinality, $\mathcal{O}(n^2)$, and parity). The solid line and shaded regions correspond to the mean and standard deviation, respectively, over 200 different initialisations for training. Points represent ensemble averages over independent training runs, reproducing the dense benchmark behaviour established in Ref.~\cite{sqrbm_Demidik}.}
    \label{fig:dense_baseline}
\end{figure}

As shown in Fig.~\ref{fig:dense_baseline}, our numerical simulations reproduce the qualitative and quantitative trends observed in Ref.~\cite{sqrbm_Demidik}, confirming the fidelity of our quantum state simulation and variational training procedures. Crucially, these dense architectures ($k = n$) define the asymptotic performance frontier against which localised connectivity constraints can be systematically evaluated.
\section{Parity requires full connectivity}
\label{app:parity}

\begin{proposition}
\label{prop:parity}
Let $q_{\mathrm{par}}$ be the uniform distribution over even-parity bitstrings. If the connectivity $k<n$, for every number of hidden units $m$, every hidden operator set $\Wh$ and all parameters $\theta$,
\begin{equation}
    \DKL(q_{\mathrm{par}}\,\|\,p_\theta)\;\ge\;\ln 2 ,
    \label{eq:parity}
\end{equation}

with equality if and only if $p_\theta$ is the uniform distribution.
\end{proposition}

The idea is that, for $k<n$, no term of $\log\widetilde p(v)$ depends on all $n$ bits at once, whereas parity is a property of all $n$ bits together, as even a single flip in any of the bits changes the parity. 

\emph{Proof.} Let us write $s(v_i)=(-1)^{v_i}$ and the parity of a string, $v$ as $\chi(v)=\prod_{i=1}^n s(v_i)$, so that $\chi(v)=+1$ on the set $E$ of even-parity strings and $\chi(v)=-1$ on the set $O$ of odd-parity strings, with $|E|=|O|=2^{n-1}$ and $q_{\mathrm{par}}=\mathbf{1}_E/|E|$.

From Eq.~\eqref{eq:p-unnormalized},
\begin{equation}
    \log p_\theta(v) = -\beta\sum_{i=1}^n a^Z_i\, s(v_i)
    + \sum_{j=1}^m \log\cosh\!\big(\beta\,\|\Phi_j(v)\|\big) - \log Z ,
\end{equation}
For a $k$-local model each $\Phi_j(v)$ depends only on the $k<n$ bits in
$\mathcal N_k(j)$. Every term on the right, therefore, depends on a proper subset of
the sites. For any such term $h(v_S)$, one can show that $\sum_v \chi(v)\,h(v_S)=0$. This is based on pairing each $v$ with the string obtained by flipping one site $i\notin S$ reverses the sign of $\chi$ and leaves $h$ unchanged. Hence $\sum_v\chi(v)\log p_\theta(v)=0$, i.e.

\begin{equation}
    \sum_{v\in E}\log p_\theta(v)=\sum_{v\in O}\log p_\theta(v).
    \label{eq:parity-balance}
\end{equation}

Now, let $\varepsilon'=\sum_{v\in O}p_\theta(v)$ denote the model's total probability on just the odd-parity strings. Using the uniformity of $q_{\mathrm{par}}$ over $E$, i.e. $p_E = 1/|E|$, we have
\begin{align}
    \DKL(q_{\mathrm{par}}\|p_\theta)
    &= \sum_{v\in E} p_E \left( \log p_E - \log p_\theta (v) \right) = \sum_{v\in E} \frac{1}{|E|} \left( - \log |E| - \log p_\theta (v)\right) \\
    &= -\log|E|-\frac{1}{|E|}\sum_{v\in E}\log p_\theta(v) \notag\\
    &= -\log|E|-\frac{1}{|O|}\sum_{v\in O}\log p_\theta(v) \qquad (\text{using \ref{eq:parity-balance})} \notag\\
    &\geq -\log|E|-
    \log\left(\frac{1}{|O|}\sum_{v\in O}p_\theta(v)\right)= -\log|E|-\log\left(\frac{\varepsilon'}{|O|}\right)
\end{align}
Here, the inequality follows from Jensen's inequality for the concave logarithmic function
\[ 
\frac{1}{|O|}\sum_{v\in O}\log p_\theta(v) \;\leq\; \log\left( \frac{1}{|O|}\sum_{v\in O}p_\theta(v) \right). 
\]
Since $|E|=|O|$, this simplifies to
\begin{equation}
    \DKL(q_{\mathrm{par}}\|p_\theta)\geq-\log\varepsilon'.
    \label{eq:parity-bound-odd}
\end{equation}

We can obtain a second bound by considering only the parity of each bitstring. Grouping the strings into even and odd sectors turns $q_{\mathrm{par}}$ into a two-outcome distribution assigning probability $1$ to even and $0$ to odd, while $p_\theta$ assigns probabilities $1-\varepsilon'$ and $\varepsilon'$, respectively. By the data-processing inequality, coarse-graining cannot increase the KL divergence. Therefore,

\begin{equation}
    \DKL(q_{\mathrm{par}}\|p_\theta)
    \geq -\log(1-\varepsilon').
    \label{eq:parity-bound-even}
\end{equation}

Combining Eqs.~\eqref{eq:parity-bound-odd} and
\eqref{eq:parity-bound-even}, we obtain
\begin{equation}
    \DKL(q_{\mathrm{par}}\|p_\theta)
    \geq \max\{-\log\varepsilon',-\log(1-\varepsilon')\}
    \geq \ln 2.
\end{equation}

The final inequality follows because the larger of
$-\log\varepsilon'$ and $-\log(1-\varepsilon')$ is minimized at
$\varepsilon'=1/2$.

It remains to establish the equality condition. Equality requires
$\varepsilon'=1/2$ and equality in the Jensen inequality used in
Eq.~\eqref{eq:parity-bound-odd}. The latter requires $p_\theta(v)$ to be
constant over $O$. Since the total probability on $O$ is $1/2$, we must
have
\begin{equation}
    p_\theta(v)=\frac{1}{2|O|},\qquad v\in O.
\end{equation}
By Eq.~\eqref{eq:parity-balance}, the geometric mean of the probabilities
over $E$ must also equal $1/(2|E|)$. Meanwhile, their arithmetic mean is
$1/(2|E|)$, since the total probability on $E$ is also $1/2$.
Equality between the arithmetic and geometric means therefore requires
$p_\theta(v)$ to be constant over $E$ as well.

Thus, $p_\theta$ must be uniform over the entire configuration space.
Conversely, the uniform distribution is attained at $\theta=0$ and gives
$\DKL(q_{\mathrm{par}}\|p_\theta)=\ln 2$. Hence equality holds if and only
if $p_\theta$ is uniform.

\hfill$\square$

\section{Random Connectivity}\label{app:random}
In this section, we present the case for random connectivity, which we define as connectivity without any prescribed geometric constraints on the connectivity mask. In Def. \ref{def:k-local-sqRBM}, the condition $C_{ij}=0$ does not, by itself, imply any particular neighbourhood structure. However, introducing a notion of neighbourhood can be useful for physical interpretation. In the main text, we emphasise that the neighbourhood structure we introduce is not a necessary assumption, but rather a choice made to provide physical intuition for our CTTF study.

Furthermore, when discussing the possibility of constructing a regularised connectivity mask, we refer to a setting in which sparsity is imposed by independently deciding, for each pair $(i,j)$, whether $C_{ij}=0$, which would generally correspond to a random mask. In this section, however, we simply consider a random selection of $k$ visible sites from the $n$ available sites. This can be implemented using \texttt{rng.choice()} with a generator instance created through \texttt{np.random.default\_rng()}.

\begin{figure}
    \centering
    \includegraphics[width=0.95\linewidth]{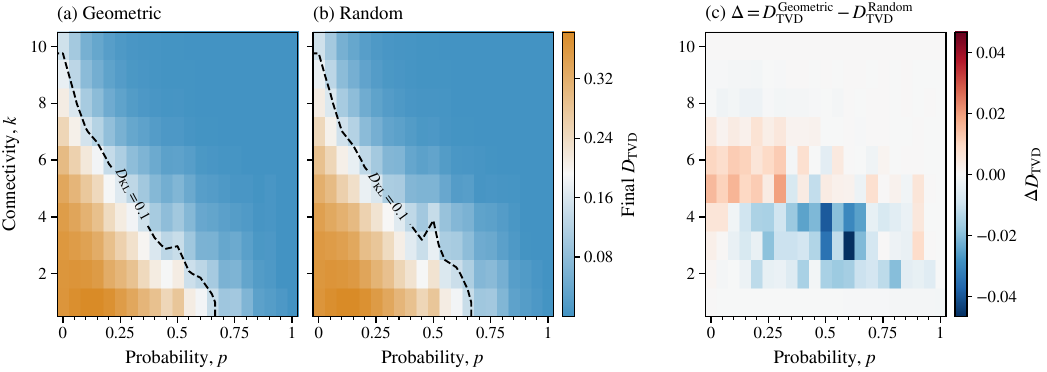}
    \caption{\textbf{Final total variation distance} $D_{\mathrm{TVD}}$ of the sqRBM-XYZ model ($n = 10$, $m = 16$) as a function of the probability $p$ and the connectivity $k$, for (a) geometric and (b) random connectivity. Each cell shows the value at the end of training, averaged over 50 independent samples at each $p$ value for the CTTF. Panels (a) and (b) share a colour scale, with blue indicating low and orange high $\TVD$. The dashed line marks the $k^*(q)$ contour. (c) Difference $\Delta = \TVD^{\mathrm{Geometric}} - \TVD^{\mathrm{random}}$. Blue regions ($\Delta < 0$) are those where the geometric model achieves the lower error, and red regions ($\Delta > 0$) those where the random model does.}
    \label{fig:random}
\end{figure}

We present the results for random connectivity in the CTTF in Fig.~\ref{fig:random}, where we compare it with the `geometrically local' connectivity results. In this case, the geometrically local version performs only marginally better. However, we do not claim that this is true for all datasets. The decision of whether to take a geometric or random version of the connectivity mask is also a dataset dependent question. 

In some cases, where correlations between two individual bits are present, but are not local (e.g., the computational-basis distribution of Bell pairs formed between distant sites), the random connectivity mask will do better. In the case the correlations exist between neighbouring bits, the geometric mask will do better. 

\section{Hardware cost of k-local thermal-state preparation}
\label{app:hardware}
\textit{Circuit.} 
The Gibbs state of the sqRBM Hamiltonian $H_S$ is purified by a bath copy $B$ of the $n+m$ system qubits, starting from the ThermoField Double (TFD) state of the field terms $\sum_q a_q Z_q$ \cite{TakahashiUmezawa1996}. One layer of the preparation circuit consists of two parts. The first is a Trotter step $e^{-iH_S\tau}$ on $S$ together with its complex conjugate on $B$, which leaves a TFD of $H_S$ invariant. The second is a system--bath coupling \[e^{-i\gamma(X_qX_{q'}+Z_qZ_{q'})}\] on every pair $(q,q')$ \cite{WuHsieh2019, Zhu2020TFD}. The coupling is required, since without it the spectrum of the reduced system state cannot change. Only the Trotter step depends on the mask, through its $3mk$ couplings $Z_i\sigma^P_j$ per copy. A full preparation uses $L$ such layers, where $L$ depends on $\beta$ and on the target accuracy, so Fig.~\ref{fig:hardware} reports the cost per layer.\\
 
\textit{Compilation and metrics.}
Circuits are compiled with Qiskit (optimization level 3) to the calibration snapshot of \texttt{FakeMarrakesh} \cite{Qiskit2024, QiskitIBMRuntime}. The device is restricted to its largest connected set of qubits whose CZ and readout errors are below $5\%$ (94 of 156 qubits), mirroring the exclusion of faulty components on real devices \cite{IBMQuantum}. We report the number of two-qubit gates $N_{2Q}$ and the estimated success probability $\mathrm{ESP}=\prod_o(1-\varepsilon_o)$, where the product runs over all gates and readouts and $\varepsilon_o$ is the calibrated error of each operation on its assigned physical qubits. Compiling the same circuit without connectivity constraints isolates the routing overhead.\\
 
\textit{Why these metrics.}
On current hardware, the cost of all-to-all connectivity is set by noise rather than by run time. The time per shot is dominated by the repetition delay ($250\,\mu\mathrm{s}$, against at most $70\,\mu\mathrm{s}$ of circuit time here), whereas every additional two-qubit gate, including those introduced by routing, adds error. $N_{2Q}$ and the ESP measure this cost directly \cite{Murali2019, Nishio2020}. The ESP counts any error as fatal and neglects idle decoherence and crosstalk, so it is not an absolute fidelity. It does, however, treat all $k$ alike, so ratios between values of $k$ are meaningful. 

\section{Numerical Methodology}\label{app:methods}
This section details the optimisation hyperparameters, initialisation strategies, system configurations, and software acceleration techniques used to ensure numerical stability and full reproducibility of the computational results.

For the training of the benchmarks datasets defined in Demidik \textit{et al.}, we choose the same methodology as their paper in order to provide a fair comparison. This includes initialisation, and training budget. We also introduce a gradient clipping of $\pm 5$ in order to ensure safe training. 

For the CTTF runs, we use the following methodology.
\subsection*{System Configuration and Dataset Parameters}
All optimisation runs were conducted across various system sizes (visible and hidden) according to Table \ref{tab:m_n}, and an inverse temperature of $\beta = 1.0$. The structural connectivity parameter $k$ (connectivity range) was varied systematically across all valid integer values $k \in \{1, 2, \dots, n\}$, where $n$ is the visible layer size. For each target probability distribution parameter $p$, a total of $50$ independent dataset instances were drawn without replacement from a pool of $100$ available samples (using a fixed dataset selection seed on each sample, 42 in our case). The code to generate these datasets is given in Ref. \cite{Verma2026_klocalsqrbm}.
\begin{table}[h]
    \centering

    \begin{tabular}{lccccc}
        \toprule
        Target & $n=8$ & $n=9$ & $n=10$ & $n=11$ & $n=12$\\
        \midrule
        Bars and stripes      & 5 & -- & 7 & -- & -- \\
        Cardinality           & 7 & -- & 9 & -- & --\\
        $\mathcal{O}(n^2)$    & 10 & -- & 17 & -- & --\\
        Parity                & 18 & -- & 59 & -- & --\\
        \midrule
        CTTF ($p=0$)          & 6 & 9 & 16 & 30 & 64\\
        \bottomrule
    \end{tabular}

    \caption{Hidden-layer sizes $m_n$ used in the main text. For the generic and CTTF datasets, the table shows the smallest $m$ for which the dense ($k=n$) model we train reaches a $\DKL<0.1$ in order to correctly normalise Fig.\ref{fig:connectivity_dependence} and Fig. \ref{fig:phase_diagram}. For the CTTF row, these numbers reflect the $\lceil m_{\text{avg}} \rceil$ after training with a fixed budget of 2000 iterations over 50 samples of the CTTF dataset. For the standard datasets, we do not take odd $n$ values, as the cardinality cannot be generated for those values. For the CTTF, refer to Fig.~\ref{fig:n_m_threshold} for the values of $n$ and $m$.}
    \label{tab:m_n}
\end{table}
\subsection*{Connectivity-Dependent Initialisation}
To prevent exploding initial energies in highly connected network topologies ($k \gg 1$), parameter initialisation is scaled dynamically based on the connectivity value, $k$ at any given network size. All model parameters, namely the visible field bias $a_v$, hidden field bias $b_h$, and visible-hidden coupling tensor $W$, are independently sampled from a scaled uniform distribution:
\begin{equation}
\theta_{\text{init}} \sim \mathcal{U}\left( -\frac{1}{\sqrt{k}}, \, \frac{1}{\sqrt{k}} \right)
\label{eq:connectivity_init}
\end{equation}

\subsection*{Optimiser and Hyperparameter Selection}
Model parameters were optimised by minimising the Kullback--Leibler (KL) divergence, $D_{\text{KL}}(p_{\text{data}} \parallel p_v)$, using the \textsc{AMSGrad} variant of Adam \cite{reddi2018convergence}. The training hyperparameters are defined in accordance with Demidik \textit{et al.} \cite{sqrbm_Demidik}, with 
learning rate,  $\eta = 0.05$, first-moment decay rate $\beta_1 = 0.9$, Second-Moment Decay Rate $\beta_2 = 0.999$. Further, when using AMSGrad, we define the AMSGrad division stability constant $\epsilon_{\text{AMS}} = 10^{-8}$ \cite{reddi2018convergence}.  A fixed budget of $N_{\text{iter}} = 2000$ optimisation steps per sample is taken when describing ``final $\DKL$ or $\TVD$". When computing the logarithmic KL Divergence values, we ensure stability by taking a stability constant ($\text{TOL} = 10^{-8}$ ) added inside logarithmic divergence evaluations. 
\subsection*{ Computational Acceleration and Numerical Stability}
The numerical framework is built in Python using \textsc{JAX} \cite{bradbury2018jax}. To achieve high performance while maintaining strict numerical precision, several computational design patterns were implemented:

\begin{enumerate}
    \item \textbf{XLA Loop Compilation via \texttt{jax.lax.scan}:} The entire $2000$-iteration \textsc{AMSGrad} update loop is wrapped inside \texttt{jax.lax.scan}. This compiles the entire iterative optimisation procedure into a single unrolled XLA (Accelerated Linear Algebra) executable, eliminating Python interpreter host-to-device dispatch overhead.
    
    \item \textbf{Batched Hardware Vectorisation via \texttt{jax.vmap}:} Independent target distributions and parameter sets are parallelised across GPU threads using \texttt{jax.vmap}. Execution is performed in mini-batches of $32$ concurrent instances.

    \item \textbf{Dense Connectivity Masking:} Rather than using sparse linear algebra operations, spatial connectivity constraints are enforced via a dense binary topology mask $M \in \{0, 1\}^{n \times m}$. The mask is applied via element-wise multiplication on the coupling tensor $W$ during energy computation and gradient backpropagation, preserving vectorisation speed on hardware accumulators while setting disallowed interaction channels to zero.
\end{enumerate}

\bibliographystyle{apsrev4-2}
\bibliography{biblio-new}
\end{document}

%% file: connectivity_figure.tex
\begin{tikzpicture}[
    x=0.8cm, y=0.8cm,
]
    \definecolor{lightbrown}{RGB}{195,166,137}
    \definecolor{darkbrown}{RGB}{81,69,56}

    \def\drawmatrix#1#2#3#4#5#6{
        \begin{scope}[shift={(#1,#2)}]

            \fill[lightbrown] (0,0) rectangle (4,4);

            \foreach \j in {0,...,9} {
                \pgfmathtruncatemacro{\y}{9-\j}
                \foreach \c in {1,...,#3} {
                    \pgfmathtruncatemacro{\x}{mod(\j + \c - 1 + #4 + 10, 10)}
                    \fill[darkbrown] (\x*0.4, \y*0.4) rectangle ++(0.4, 0.4);
                }
            }

            \draw[step=0.4, white, thick] (0,0) grid (4,4);

            \draw[thick, darkbrown] (0,0) rectangle (4,4);

            \node[
                font=\small\bfseries,
                anchor=west,
                text=darkbrown
            ] at (0, 4.35) {#5};

            \node[
                font=\small,
                text=darkbrown
            ] at (2, 4.35) {#6};

            \node[
                font=\scriptsize,
                text=darkbrown
            ] at (2, -0.3) {Visible $i$};

            \node[
                font=\scriptsize,
                text=darkbrown,
                rotate=90
            ] at (-0.3, 2) {Hidden $j$};

        \end{scope}
    }

    \drawmatrix{0}{0}{10}{0}{(a)}{\(k=10\)}

    \drawmatrix{5.5}{0}{6}{-2}{(b)}{\(k=6\)}

    \drawmatrix{0}{-5.1}{4}{-1}{(c)}{\(k=4\)}

    \drawmatrix{5.5}{-5.1}{2}{0}{(d)}{\(k=2\)}

    \node[
        font=\small,
        draw=darkbrown!60,
        fill=lightbrown!15,
        rounded corners,
        inner sep=8pt,
        text=darkbrown
    ] at (4.75, -6.7) {
        \(\displaystyle
        \sum_{i=1}^n C_{ij}=k
        \qquad
        \text{for every hidden unit } j
        \)
    };

\end{tikzpicture}

%% file: biblio-new.bib
@misc{Verma2026_klocalsqrbm,
  author       = {Harkirat Verma},
  title        = {k-Local sqRBM : a locally connected sqRBM, with MIPT based datasets},
  year         = {2026},
  publisher    = {GitHub},
  journal      = {GitHub repository},
  howpublished = {\url{https://github.com/vermanster/k-local_sqRBM}},
  }

@article{qbm_BP, title={On the sample complexity of quantum Boltzmann machine learning}, volume={7}, url={http://dx.doi.org/10.1038/s42005-024-01763-x}, DOI={10.1038/s42005-024-01763-x}, abstractNote={<jats:title>Abstract</jats:title>
          <jats:p>Quantum Boltzmann machines (QBMs) are machine-learning models for both classical and quantum data. We give an operational definition of QBM learning in terms of the difference in expectation values between the model and target, taking into account the polynomial size of the data set. By using the relative entropy as a loss function, this problem can be solved without encountering barren plateaus. We prove that a solution can be obtained with stochastic gradient descent using at most a polynomial number of Gibbs states. We also prove that pre-training on a subset of the QBM parameters can only lower the sample complexity bounds. In particular, we give pre-training strategies based on mean-field, Gaussian Fermionic, and geometrically local Hamiltonians. We verify these models and our theoretical findings numerically on a quantum and a classical data set. Our results establish that QBMs are promising machine learning models.</jats:p>}, number={1}, journal={Communications Physics}, publisher={Springer Science and Business Media LLC}, author={Coopmans, Luuk and Benedetti, Marcello}, year={2024}, month=aug, language={en} }

@article{qbm_2, title={Variational quantum Boltzmann machines}, volume={3}, url={http://dx.doi.org/10.1007/s42484-020-00033-7}, DOI={10.1007/s42484-020-00033-7}, abstractNote={<jats:title>Abstract</jats:title><jats:p>This work presents a novel realization approach to quantum Boltzmann machines (QBMs). The preparation of the required Gibbs states, as well as the evaluation of the loss function’s analytic gradient, is based on variational quantum imaginary time evolution, a technique that is typically used for ground-state computation. In contrast to existing methods, this implementation facilitates near-term compatible QBM training with gradients of the actual loss function for arbitrary parameterized Hamiltonians which do not necessarily have to be fully visible but may also include hidden units. The variational Gibbs state approximation is demonstrated with numerical simulations and experiments run on real quantum hardware provided by IBM Quantum. Furthermore, we illustrate the application of this variational QBM approach to generative and discriminative learning tasks using numerical simulation.</jats:p>}, number={1}, journal={Quantum Machine Intelligence}, publisher={Springer Science and Business Media LLC}, author={Zoufal, Christa and Lucchi, Aurélien and Woerner, Stefan}, year={2021}, month=feb, language={en} }

@article{qbm_amin, title={Quantum Boltzmann Machine}, volume={8}, url={http://dx.doi.org/10.1103/physrevx.8.021050}, DOI={10.1103/physrevx.8.021050}, number={2}, journal={Physical Review X}, publisher={American Physical Society (APS)}, author={Amin, Mohammad H. and Andriyash, Evgeny and Rolfe, Jason and Kulchytskyy, Bohdan and Melko, Roger}, year={2018}, month=may, language={en} }

@article{sqrbm_Demidik, title={Expressive equivalence of classical and quantum restricted Boltzmann machines}, volume={8}, url={http://dx.doi.org/10.1038/s42005-025-02353-1}, DOI={10.1038/s42005-025-02353-1}, abstractNote={<jats:title>Abstract</jats:title>
                  <jats:p>The development of generative models for quantum machine learning has faced challenges such as trainability and scalability. A notable example is the quantum restricted Boltzmann machine (QRBM), where non-commuting Hamiltonians make gradient evaluation computationally demanding, even on fault-tolerant devices. In this work, we propose a semi-quantum restricted Boltzmann machine (sqRBM), a model designed to overcome difficulties associated with QRBMs. The sqRBM Hamiltonian commutes in the visible subspace while remaining non-commuting in the hidden subspace, enabling us to derive closed-form expressions for output probabilities and gradients. Our analysis shows that, for learning a given distribution, a classical model requires three times more hidden units than an sqRBM. Numerical simulations with up to 100 units validate this prediction. With reduced resource demands, sqRBMs provide a feasible framework for early quantum generative models.</jats:p>}, number={1}, journal={Communications Physics}, publisher={Springer Science and Business Media LLC}, author={Demidik, Maria and Tüysüz, Cenk and Piatkowski, Nico and Grossi, Michele and Jansen, Karl}, year={2025}, month=oct, language={en} }

@article{Pilati2020, title={Simulating disordered quantum Ising chains via dense and sparse restricted Boltzmann machines}, volume={101}, url={http://dx.doi.org/10.1103/physreve.101.063308}, DOI={10.1103/physreve.101.063308}, number={6}, journal={Physical Review E}, publisher={American Physical Society (APS)}, author={Pilati, S. and Pieri, P.}, year={2020}, month=june, language={en} }

@article{DengLiDasSarma2017, title={Quantum Entanglement in Neural Network States}, volume={7}, url={http://dx.doi.org/10.1103/PhysRevX.7.021021}, DOI={10.1103/physrevx.7.021021}, number={2}, journal={Physical Review X}, publisher={American Physical Society (APS)}, author={Deng, Dong-Ling and Li, Xiaopeng and Das Sarma, S.}, year={2017}, month=may, language={en} }

@article{sarma_frbm, title={Machine learning topological states}, volume={96}, url={http://dx.doi.org/10.1103/physrevb.96.195145}, DOI={10.1103/physrevb.96.195145}, number={19}, journal={Physical Review B}, publisher={American Physical Society (APS)}, author={Deng, Dong-Ling and Li, Xiaopeng and Das Sarma, S.}, year={2017}, month=nov, language={en} }

@inproceedings{NIPS2011_min_m,
 author = {Montufar, Guido and Rauh, Johannes and Ay, Nihat},
 booktitle = {Advances in Neural Information Processing Systems},
 editor = {J. Shawe-Taylor and R. Zemel and P. Bartlett and F. Pereira and K. Weinberger},
 pages = {},
 publisher = {Curran Associates, Inc.},
 title = {Expressive Power and Approximation Errors of Restricted Boltzmann Machines},
 url = {https://proceedings.neurips.cc/paper_files/paper/2011/file/8e98d81f8217304975ccb23337bb5761-Paper.pdf},
 volume = {24},
 year = {2011}
}

@article{Ackley1985,
  author  = {Ackley, David H. and Hinton, Geoffrey E. and Sejnowski, Terrence J.},
  title   = {A Learning Algorithm for Boltzmann Machines},
  journal = {Cognitive Science},
  volume  = {9},
  number  = {1},
  pages   = {147--169},
  year    = {1985},
  doi     = {10.1207/s15516709cog0901_7}
}

@article{Hinton_2002, title={Training Products of Experts by Minimizing Contrastive Divergence}, volume={14}, url={http://dx.doi.org/10.1162/089976602760128018}, DOI={10.1162/089976602760128018}, abstractNote={<jats:p>It is possible to combine multiple latent-variable models of the same data by multiplying their probability distributions together and then renormalizing. This way of combining individual “expert” models makes it hard to generate samples from the combined model but easy to infer the values of the latent variables of each expert, because the combination rule ensures that the latent variables of different experts are conditionally independent when given the data. A product of experts (PoE) is therefore an interesting candidate for a perceptual system in which rapid inference is vital and generation is unnecessary. Training a PoE by maximizing the likelihood of the data is difficult because it is hard even to approximate the derivatives of the renormalization term in the combination rule. Fortunately, a PoE can be trained using a different objective function called “contrastive divergence” whose derivatives with regard to the parameters can be approximated accurately and efficiently. Examples are presented of contrastive divergence learning using several types of expert on several types of data.</jats:p>}, number={8}, journal={Neural Computation}, publisher={MIT Press}, author={Hinton, Geoffrey E.}, year={2002}, month=aug, pages={1771–1800}, language={en} }

@inproceedings{SalakhutdinovHinton2009,
  author    = {Salakhutdinov, Ruslan and Hinton, Geoffrey E.},
  title     = {Deep Boltzmann Machines},
  booktitle = {Proceedings of the Twelfth International Conference on Artificial Intelligence and Statistics},
  volume    = {5},
  pages     = {448--455},
  year      = {2009}
}

@article{CarleoTroyer2017,
  author  = {Carleo, Giuseppe and Troyer, Matthias},
  title   = {Solving the Quantum Many-Body Problem with Artificial Neural Networks},
  journal = {Science},
  volume  = {355},
  number  = {6325},
  pages   = {602--606},
  year    = {2017},
  doi     = {10.1126/science.aag2302}
}

@article{TorlaiMelko2016,
  author  = {Torlai, Giacomo and Melko, Roger G.},
  title   = {Learning Thermodynamics with Boltzmann Machines},
  journal = {Physical Review B},
  volume  = {94},
  pages   = {165134},
  year    = {2016},
  doi     = {10.1103/PhysRevB.94.165134}
}

@article{Biamonte2017,
  author  = {Biamonte, Jacob and Wittek, Peter and Pancotti, Nicola and Rebentrost, Patrick and Wiebe, Nathan and Lloyd, Seth},
  title   = {Quantum Machine Learning},
  journal = {Nature},
  volume  = {549},
  pages   = {195--202},
  year    = {2017},
  doi     = {10.1038/nature23474}
}

@article{KieferovaWiebe2017,
  author  = {Kieferová, Mária and Wiebe, Nathan},
  title   = {Tomography and Generative Training with Quantum Boltzmann Machines},
  journal = {Physical Review A},
  volume  = {96},
  pages   = {062327},
  year    = {2017},
  doi     = {10.1103/PhysRevA.96.062327}
}

@article{LiChenFisher2018,
  author  = {Li, Yaodong and Chen, Xiao and Fisher, Matthew P. A.},
  title   = {Quantum Zeno Effect and the Many-Body Entanglement Transition},
  journal = {Physical Review B},
  volume  = {98},
  pages   = {205136},
  year    = {2018},
  doi     = {10.1103/PhysRevB.98.205136}
}

@article{SkinnerRuhmanNahum2019,
  author  = {Skinner, Brian and Ruhman, Jonathan and Nahum, Adam},
  title   = {Measurement-Induced Phase Transitions in the Dynamics of Entanglement},
  journal = {Physical Review X},
  volume  = {9},
  pages   = {031009},
  year    = {2019},
  doi     = {10.1103/PhysRevX.9.031009}
}

@article{ChoiEtAl2020,
  author  = {Choi, Soonwon and Bao, Yimu and Qi, Xiao-Liang and Altman, Ehud},
  title   = {Quantum Error Correction in Scrambling Dynamics and Measurement-Induced Phase Transition},
  journal = {Physical Review Letters},
  volume  = {125},
  pages   = {030505},
  year    = {2020},
  doi     = {10.1103/PhysRevLett.125.030505}
}

@inproceedings{Salakhutdinov2010,
  title={Efficient Learning of Deep Boltzmann Machines},
  author={Ruslan Salakhutdinov and H. Larochelle},
  booktitle={International Conference on Artificial Intelligence and Statistics},
  year={2010},
  url={https://api.semanticscholar.org/CorpusID:9383489}
}

@article{HintonOsinderoTeh2006,
  author  = {Hinton, Geoffrey E. and Osindero, Simon and Teh, Yee-Whye},
  title   = {A Fast Learning Algorithm for Deep Belief Nets},
  journal = {Neural Computation},
  volume  = {18},
  number  = {7},
  pages   = {1527--1554},
  year    = {2006},
  doi     = {10.1162/neco.2006.18.7.1527}
}

@article{Hinton2006,
  author  = {Hinton, Geoffrey E. and Salakhutdinov, Ruslan R.},
  title   = {Reducing the Dimensionality of Data with Neural Networks},
  journal = {Science},
  volume  = {313},
  number  = {5786},
  pages   = {504--507},
  year    = {2006},
  doi     = {10.1126/science.1127647}
}

@article{TorlaiMelko2020,
  author  = {Torlai, Giacomo and Melko, Roger G.},
  title   = {Machine Learning Quantum States in the {NISQ} Era},
  journal = {Annual Review of Condensed Matter Physics},
  volume  = {11},
  pages   = {325--344},
  year    = {2020},
  doi     = {10.1146/annurev-conmatphys-031119-050651}
}

@article{Li2020, title={Quantum Generative Adversarial Network: A Survey}, volume={64}, url={http://dx.doi.org/10.32604/cmc.2020.010551}, DOI={10.32604/cmc.2020.010551}, number={1}, journal={Computers, Materials \& Continua}, publisher={Tech Science Press}, author={Li, Tong and Zhang, Shibin and Xia, Jinyue}, year={2020}, pages={401–438}, language={en} }

@article{Rudolph2024, title={Trainability barriers and opportunities in quantum generative modeling}, volume={10}, url={http://dx.doi.org/10.1038/s41534-024-00902-0}, DOI={10.1038/s41534-024-00902-0}, abstractNote={<jats:title>Abstract</jats:title><jats:p>Quantum generative models provide inherently efficient sampling strategies and thus show promise for achieving an advantage using quantum hardware. In this work, we investigate the barriers to the trainability of quantum generative models posed by barren plateaus and exponential loss concentration. We explore the interplay between explicit and implicit models and losses, and show that using quantum generative models with explicit losses such as the KL divergence leads to a new flavor of barren plateaus. In contrast, the implicit Maximum Mean Discrepancy loss can be viewed as the expectation value of an observable that is either low-bodied and provably trainable, or global and untrainable depending on the choice of kernel. In parallel, we find that solely low-bodied implicit losses cannot in general distinguish high-order correlations in the target data, while some quantum loss estimation strategies can. We validate our findings by comparing different loss functions for modeling data from High-Energy-Physics.</jats:p>}, number={1}, journal={npj Quantum Information}, publisher={Springer Science and Business Media LLC}, author={Rudolph, Manuel S. and Lerch, Sacha and Thanasilp, Supanut and Kiss, Oriel and Shaya, Oxana and Vallecorsa, Sofia and Grossi, Michele and Holmes, Zoë}, year={2024}, month=nov, language={en} }

@inproceedings{reid2009_pinsker,
  author    = {Mark D. Reid and Robert C. Williamson},
  title     = {Generalised {P}insker Inequalities},
  booktitle = {Proceedings of the 22nd Annual Conference on Learning Theory (COLT 2009)},
  year      = {2009},
  eprint    = {0906.1244},
  archivePrefix = {arXiv},
  url       = {https://arxiv.org}
}

@inproceedings{Lee2011,
  author    = {Sohn, Kihyuk and Jung, Dae Yon and Lee, Honglak and Hero, Alfred O.},
  title     = {Efficient learning of sparse, distributed, convolutional feature
               representations for object recognition},
  booktitle = {2011 International Conference on Computer Vision (ICCV)},
  publisher = {IEEE},
  pages     = {2643--2650},
  year      = {2011},
  doi       = {10.1109/ICCV.2011.6126554}
}

@article{ChenDeng2018,
  author  = {Chen, Jing and Cheng, Song and Xie, Haidong and Wang, Lei and Xiang, Tao},
  title   = {Equivalence of Restricted Boltzmann Machines and Tensor Network States},
  journal = {Physical Review B},
  volume  = {97},
  number  = {8},
  pages   = {085104},
  year    = {2018},
  doi     = {10.1103/PhysRevB.97.085104}
}

@article{Lu2020, title={Entanglement area law for shallow and deep quantum neural network states}, volume={22}, url={http://dx.doi.org/10.1088/1367-2630/ab8262}, DOI={10.1088/1367-2630/ab8262}, abstractNote={<jats:title>Abstract</jats:title>
               <jats:p>A study of the artificial neural network representation of quantum many-body states is presented. The locality and entanglement properties of states for shallow and deep quantum neural networks are investigated in detail. By introducing the notion of local quasi-product states, for which the locally connected shallow feed-forward neural network states and restricted Boltzmann machine states are special cases, we show that Rényi entanglement entropies of all these states obey the entanglement area law. Besides, we also investigate the entanglement features of deep Boltzmann machine states and show that locality constraints imposed on the neural networks make the states obey the entanglement area law. Finally, as an application, we apply the notion of Rényi entanglement entropy to understand the power of neural networks, and show that image classification problems can be efficiently solved must obey the area law.</jats:p>}, number={5}, journal={New Journal of Physics}, publisher={IOP Publishing}, author={Jia, Zhih-Ahn and Wei, Lu and Wu, Yu-Chun and Guo, Guang-Can and Guo, Guo-Ping}, year={2020}, month=may, pages={053022} }

@inproceedings{reddi2018convergence,
  title     = {On the Convergence of {A}dam and Beyond},
  author    = {Reddi, Sashank J. and Kale, Satyen and Kumar, Sanjiv},
  booktitle = {International Conference on Learning Representations (ICLR)},
  year      = {2018}
}

@software{bradbury2018jax,
  author  = {Bradbury, James and Frostig, Roy and Hawkins, Peter and Johnson, Matthew James and Leary, Chris and Maclaurin, Dougal and Necula, George and Paszke, Adam and Vander{P}las, Jake and Wanderman-{M}ilne, Skye and Zhang, Qiao},
  title   = {{JAX}: composable transformations of {P}ython+{N}um{P}y programs},
  url     = {http://github.com/jax-ml/jax},
  version = {0.3.13},
  year    = {2018}
}

@article{TakahashiUmezawa1996,
  author  = {Takahashi, Yasushi and Umezawa, Hiroomi},
  title   = {Thermo Field Dynamics},
  journal = {Int. J. Mod. Phys. B},
  volume  = {10},
  pages   = {1755},
  year    = {1996},
  note    = {Reprint of Collect. Phenom. \textbf{2}, 55 (1975)}
}

@article{WuHsieh2019,
  author        = {Wu, Jingxiang and Hsieh, Timothy H.},
  title         = {Variational Thermal Quantum Simulation via Thermofield Double States},
  journal       = {Phys. Rev. Lett.},
  volume        = {123},
  pages         = {220502},
  year          = {2019},
  eprint        = {1811.11756},
  archivePrefix = {arXiv}
}

@article{Zhu2020TFD,
  author        = {Zhu, D. and Johri, S. and Linke, N. M. and Landsman, K. A. and
                   Huerta Alderete, C. and Nguyen, N. H. and Matsuura, A. Y. and
                   Hsieh, T. H. and Monroe, C.},
  title         = {Generation of thermofield double states and critical ground states
                   with a quantum computer},
  journal       = {Proc. Natl. Acad. Sci. U.S.A.},
  volume        = {117},
  pages         = {25402},
  year          = {2020},
  eprint        = {1906.02699},
  archivePrefix = {arXiv}
}

@misc{Qiskit2024,
  author        = {Javadi-Abhari, Ali and others},
  title         = {Quantum computing with {Qiskit}},
  year          = {2024},
  eprint        = {2405.08810},
  archivePrefix = {arXiv},
  primaryClass  = {quant-ph}
}

@misc{QiskitIBMRuntime,
  author       = {{Qiskit contributors}},
  title        = {qiskit-ibm-runtime},
  howpublished = {\url{https://github.com/Qiskit/qiskit-ibm-runtime}},
  note         = {Version 0.50.0; fake backends contain calibration snapshots of IBM devices}
}

@misc{IBMQuantum,
  author       = {{IBM Quantum}},
  title        = {{IBM Quantum Platform}},
  howpublished = {\url{https://quantum.cloud.ibm.com}},
}

@article{data_inspired_QCBM, title={Problem-informed graphical quantum generative learning}, volume={11}, url={http://dx.doi.org/10.1088/2058-9565/ae73b0}, DOI={10.1088/2058-9565/ae73b0}, abstractNote={<jats:title>Abstract</jats:title>
                  <jats:p>Leveraging the intrinsic probabilistic nature of quantum systems, generative quantum machine learning (QML) offers the potential to outperform classical learning models. Current generative QML algorithms mostly rely on general-purpose models that, while being very expressive, face several training challenges. One potential way to address these setbacks is by constructing problem-informed models that are capable of more efficient training on structured problems. In particular, probabilistic graphical models provide a flexible framework for representing structure in generative learning problems and can thus be exploited to incorporate inductive bias into QML algorithms. In this work, we propose a problem-informed quantum circuit Born machine Ansatz for learning the joint probability distribution of random variables, with independence relations efficiently represented by a Markov network (MN). We further demonstrate the applicability of the MN framework in constructing generative learning benchmarks and compare our model’s performance to previous designs, showing that it outperforms problem-agnostic circuits. Based on a preliminary analysis of trainability, we narrow down the class of MNs to those exhibiting favourable trainability properties. Finally, we discuss the potential of our model to offer quantum advantage in the context of generative learning, and present a practical scenario demonstrating the scalability of the approach.</jats:p>}, number={3}, journal={Quantum Science and Technology}, publisher={IOP Publishing}, author={Bakó, Bence and Nagy, Dániel T R and Hága, Péter and Kallus, Zsófia and Zimborás, Zoltán}, year={2026}, month=june, pages={035012} }

@inproceedings{Murali2019,
  author        = {Murali, Prakash and Baker, Jonathan M. and Javadi-Abhari, Ali and
                   Chong, Frederic T. and Martonosi, Margaret},
  title         = {Noise-Adaptive Compiler Mappings for Noisy Intermediate-Scale
                   Quantum Computers},
  booktitle     = {Proceedings of the Twenty-Fourth International Conference on
                   Architectural Support for Programming Languages and Operating
                   Systems (ASPLOS)},
  year          = {2019},
  eprint        = {1901.11054},
  archivePrefix = {arXiv}
}

@article{Nishio2020,
  author        = {Nishio, Shin and Pan, Yulu and Satoh, Takahiko and Amano, Hideharu
                   and Van Meter, Rodney},
  title         = {Extracting Success from {IBM}'s 20-Qubit Machines Using
                   Error-Aware Compilation},
  journal       = {ACM J. Emerg. Technol. Comput. Syst.},
  volume        = {16},
  pages         = {32},
  year          = {2020},
  eprint        = {1903.10963},
  archivePrefix = {arXiv}
}
